\documentclass[11pt]{article}
\usepackage[margin=1in]{geometry}
\usepackage[T1]{fontenc}
\usepackage{lmodern}
\usepackage{microtype}
\usepackage{amsmath}
\usepackage{amssymb}
\usepackage{amsthm}
\usepackage[numbers,sort&compress]{natbib}
\usepackage{xcolor}
\usepackage{float}
\usepackage{graphicx}
\usepackage{subcaption}
\usepackage{hyperref}
\usepackage{thmtools}
\usepackage{thm-restate}
\usepackage{cleveref}
\crefname{corollary}{Corollary}{Corollaries}
\crefname{algorithm}{Algorithm}{Algorithms}
\Crefname{algorithm}{Algorithm}{Algorithms}
\usepackage{comment}
\usepackage{booktabs}
\usepackage{braket}
\usepackage{algorithm}
\usepackage{algpseudocode}
\usepackage[inline]{enumitem}
\hypersetup{colorlinks=true, linkcolor=blue, citecolor=blue}
\newcommand{\E}{\mathbb{E}}
\newcommand{\Pp}{\mathbb{P}}
\newcommand{\ind}{\mathbf{1}}
\newcommand{\ASAP}{\mathrm{ASAP}}

\theoremstyle{plain}
\newtheorem{theorem}{Theorem}[section]
\newtheorem{lemma}[theorem]{Lemma}

\AtBeginDocument{%
  }

\begin{document}

\title{Optimizing Entanglement Distillation and Swap Decisions in Homogeneous Quantum Repeater Chains}

\author{Atreya Vedantam\\
  Indian Institute of Technology Madras\\
  Chennai, India\\
  \texttt{ee22b004@smail.iitm.ac.in}
  \and
  Krishna Jagannathan\\
  Indian Institute of Technology Madras\\
  Chennai, India\\
  \texttt{krishnaj@iitm.ac.in}}
\date{}

\maketitle

\begin{abstract}

Entanglement distribution is a fundamental function of quantum communication networks. We study the scheduling of entanglement swaps and distillations in a homogeneous quantum repeater chain in the high fidelity regime. We adopt a linearized distillation model that captures the key features of the underlying physical process. For a chain with a single repeater, we characterize the gain of a Distill-at-Expiry policy and establish its asymptotic optimality. For longer chains, we uncover a combinatorial structure underlying the Swap-ASAP rate: for a chain of length $n$, its leading-order coefficient is $C_n/(n-1)!,$ where $C_n$ is a Catalan number, reflecting the fact that each successful delivery corresponds to a binary tree of arrivals. This yields the counterintuitive finding that highly imbalanced swaps, which join a single elementary link to the remainder of the chain, account for a fraction that tends to $5/8$ of the delivery rate. We further show that the age of a delivered link has the same distribution regardless of where its final swap occurs. At highly imbalanced swaps, for the links involved, it is optimal to delay distillation on the long side while distilling immediately on the short side. Combining these insights, we design Span-Aware-Distillation, a local policy that improves on Swap-ASAP. Together, these results reveal structural principles for scheduling entanglement swaps and distillations in quantum repeater networks.

\end{abstract}

\section{Introduction}
Quantum networks \cite{Kimble2008} attract considerable attention worldwide for their role in enabling a multitude of quantum applications \cite{Wehner2018}. Many applications, such as quantum communication \cite{Gisin2007} and secure key distribution \cite{Bennett2014} in quantum cryptography, require a stable and reliable quantum network. The primary resource for communication in a quantum network is entanglement, a phenomenon unique to quantum physics. Entanglement refers to quantum particles (e.g., photons) that exhibit highly correlated behaviour even when they are arbitrarily far apart. This enables techniques such as quantum teleportation to transfer quantum information efficiently.

Hence the distribution of entanglement is an important and well-studied problem in quantum networks. A naive approach is to entangle a pair of quantum particles using quantum gates at one user, say Alice, and then send one particle of the pair to the other party, say Bob. However, if Alice and Bob are far away from each other, the entanglement typically does not survive the transmission, because the degradation grows exponentially with the transmission distance. The distribution of entanglement involves two aspects: routing, where the physical network is optimized, and scheduling, where the timing and the allocation of resources in a network are optimized. In this work, we consider entanglement scheduling.

An analogous problem in classical networks is solved by copying classical bits, which provides redundancy against lossy transmission, or by amplifying the signal. However, the no-cloning theorem rules out such solutions in quantum networks, and quantum signals cannot be noiselessly amplified. Classical bits can also be stored for long periods and in large numbers at low cost, which is not possible with quantum hardware in the near future.

The widely studied solution to this problem uses quantum repeaters, intermediate nodes between which entanglement links can be established. These repeaters then use quantum operations such as entanglement swapping \cite{Zukowski1993} to extend the links and eventually deliver high-fidelity entanglement between Alice and Bob. The simplest quantum repeater network between two end users is a line network, called a quantum repeater chain.

\subsection{Related Work}

We discuss the extent to which entanglement distribution has been modeled in the literature, and contrast these works with ours.

\textbf{Optimal policies.} A rich line of work has focused on optimal policies for entanglement routing under different models. I\~nesta et al. \cite{Inesta2023} consider a repeater chain with a memory constraint and minimize the mean end-to-end entanglement time under a fidelity constraint. However, they do not model distillation. Optimal policies in these works are computed numerically, typically by formulating the scheduling problem as a Markov decision process \cite{Shchukin2022, Inesta2023} or by reinforcement learning \cite{LiCoopmans2025}. The state of such a process records every stored link together with its age, so its size grows exponentially in the number of nodes and in the resolution with which ages are discretized. Numerical solutions are therefore limited to short chains and small memories, and the insight they provide into why a policy is optimal, or how its performance scales with the chain length, is limited. We instead derive optimal swap and distillation decisions analytically, for chains of arbitrary length. The tradeoff is that closed-form expressions are possible only in some tractable regimes, so most of our closed-form results are for the low decoherence regime.

\textbf{Analytical expressions.} Coopmans et al. \cite{Coopmans2022} and Goodenough et al. \cite{Goodenough2025} derive analytical expressions for the delivery times and the noise of repeater chains. We derive the rate of Swap-ASAP on chains of arbitrary length in closed form in the high fidelity regime, and show that its leading-order coefficient is given by the Catalan numbers. To the best of our knowledge, although our swapping and decoherence model is widely used, this expression is not known.

\textbf{Matching queues.} Zubeldia et al.~\cite{Zubeldia2023} and Bhambay et al.~\cite{Bhambay2025} model a quantum switch as a matching queue in which stored links are lost at random, and study the stability region and the throughput optimality of Max-Weight scheduling and its variants. Both study a single switch with memoryless decoherence and do not model distillation, whereas we consider multi-hop chains with a deterministic link lifetime, which captures the aging of links and makes the timing of distillation meaningful.

\textbf{Linear Programs.} Dai et al. \cite{DaiPengWin2020} formulate remote entanglement distribution in general networks as an optimization over swapping decisions and characterize optimal policies through a linear program. However, they only consider the fidelity loss due to swapping and do not model entanglement decoherence or distillation. Koutsopoulos \cite{Koutsopoulos2024} extends this to decoherence and purification in a two-link network, where the purification and swapping decisions are given by max-weight matchings. The output fidelity of the recurrence protocol \cite{Bennett1996} is a nonlinear function of the input fidelities, unlike that of the swapping protocol, so the linear program of \cite{DaiPengWin2020} does not extend directly to distillation over time. We therefore introduce a linearized distillation model in which distillation, like swapping, acts linearly on ages. 

\textbf{Distillation.} Chander et al. \cite{Chander2026} compare heuristic timings of distillation and swapping (as soon as possible, as late as possible, or discarding the older pair) on one and two hop chains with noisy memories, and find that delaying distillation until a deadline is usually best. We instead derive provably optimal decisions, analyze the steady-state rate on chains of arbitrary length, and show where delaying distillation stops being optimal: on the short side of an imbalanced swap, and on the long side at high arrival rates. Kumar et al.~\cite{Kumar2023} compute optimal policies that wait, distill or swap at a two-client switch with aging links by solving an MDP. Zang et al.~\cite{Zang2025} show that recurrence purification improves several figures of merit for non-identical inputs, and that the optimal time to purify can change abruptly with the pattern of memory decoherence. Haldar et al.~\cite{Haldar2025} design quasi-local swap and distillation policies for multiplexed chains that reduce classical communication. Unlike these works, we obtain steady-state rates and rate-dependent thresholds analytically.

\subsection{Our Contributions}
Our main contributions are the following.
\begin{itemize}
    \item[1.] \textbf{Linearized distillation model.} We introduce a linearized distillation model $(a,b)\to(a+b)/3$, where $a$ and $b$ are the ages of the constituent links, and bound its error relative to the true distilled age uniformly (\Cref{prop:approx}). This error is small in the high fidelity regime, and the model makes the timing of distillation analytically tractable.
    \item[2.] \textbf{Distill-at-Expiry for one repeater.} For an $n=2$ chain, we derive the rate of Swap-ASAP, the optimal policy without distillation (\Cref{thm:n2}). We show that a Distill-at-Expiry policy strictly improves on it at every load $\lambda T$ (\Cref{thm:strictgain}) and is asymptotically optimal in the high fidelity regime (\Cref{thm:sparsegain}).
    \item[3.] \textbf{Catalan structure of Swap-ASAP.} We derive the Swap-ASAP rate for chains of arbitrary length in closed form in the high fidelity regime. Its leading-order coefficient is $C_n/(n-1)!$, where $C_n$ is the $n$th Catalan number, because each delivery corresponds to a binary tree of arrivals (\Cref{thm:split}). For our model, no such result was known.
    \item[4.] \textbf{Imbalanced swaps dominate.} Counterintuitively, we find that \textit{highly imbalanced swaps}, which join a single elementary link to the rest of the chain, account for a fraction of the rate that tends to $5/8$, whereas \textit{balanced swaps} account for a vanishing fraction. Surprisingly, the age of a delivered link has the same distribution wherever its final swap occurs (\Cref{thm:split}).
    \item[5.] \textbf{When to distill.} Motivated by this, we derive the optimal policies on both sides of a $[1,n-1]$ swap (\Cref{thm:pairtiming,thm:pairregimes}). Delaying distillation is optimal on the side of length $n-1$, whereas distilling immediately is optimal on the side of length $1$, and these conclusions persist under the physical recurrence protocol (\Cref{thm:physical}). We combine these decisions into Span-Aware-Distillation, a local policy that distills short links only when the distillate can be swapped at once and distills longer links at expiry.
\end{itemize}

\section{Model}\label{sec:model}
We consider a homogeneous quantum repeater chain connecting Alice and Bob. We denote the chain by $[n]=\{0,1,2,\ldots,n\}$. Here, $0$ and $n$ represent Alice and Bob respectively, while $\{1,2,\ldots,n-1\}$ represent the intermediate quantum repeaters. We call all of them nodes. Other topologies, such as rings, stars \cite{Schoute2016}, recursively generated networks \cite{Chakraborty2019}, quantum switches \cite{Zubeldia2023, Bhambay2025} and square lattices \cite{Pant2017}, have also been studied, but the chain is widely studied because of its simple structure and practical realizability \cite{Inesta2023, DaiTowsley2021, Shchukin2022, LiCoopmans2025}, and we restrict our analysis to it.

If two nodes $i$ and $j$ share an entangled bipartite state, we call this an \textit{entanglement link} between $i$ and $j$. We call the connection between (not necessarily adjacent) nodes $i$ and $j$ an \textit{$(i,j)$-span}, and drop the prefix when the end nodes are clear from context. Note that entanglement links exist over spans, and multiple links can exist over the same span if multiple pairs of particles are entangled between the same nodes. The goal is to generate as many links over $(0,n)$ as possible. Pirker et al. \cite{Pirker2018} show that bipartite entanglement can in turn be used to generate multipartite entanglement if required. Hence, for simplicity, we consider only bipartite entanglement in this work.

However, Alice and Bob cannot directly generate a link over $(0,n)$. Such a link is made possible by three processes: heralded entanglement generation, entanglement swapping and entanglement distillation. Below, we describe our model of each process, together with entanglement decoherence. The physical processes that motivate this model are described in Appendix~\ref{app:physical}.

Of these processes, swapping and distillation are choices that the network can make when certain conditions are met. The set of these choices is called a policy. We first define a model for the execution of policies on the chain. We assume that each quantum repeater has a local processor with instantaneous knowledge of the links generated on spans that contain it as a node. The processor can make decisions and perform instantaneous swaps or distillations. In practice, classical communication delay is a hindrance. To circumvent this, we only consider local policies. For a policy $\pi$, let $N_n^\pi(t)$ be the number of deliveries by time $t$ from an empty initial state, and define
\begin{align}\label{eq:objective}
 R_n^\pi=\liminf_{t\to\infty}\frac{\E N_n^\pi(t)}{t},
\end{align}
and $R_n^*=\sup_\pi R_n^\pi$. For Swap-ASAP (\Cref{thm:series}), and for Distill-at-Expiry and Span-Aware-Distillation (\Cref{sec:ablation}), this limit exists (see Appendix~\ref{app:renewal}).

\subsection{Heralded Entanglement Generation}
The chain generates entanglement links over $(i,i+1)$ for all $i\in\{0,1,\ldots,n-1\}$. This process happens continuously in time. There is no limit to the number of links that can exist over a span: Dai et al.~\cite{DaiTowsley2021} show that a moderate memory size yields the same scaling of the entanglement rate with distance as an infinite memory, so for simplicity we work in the infinite memory setting. The generation is probabilistic and heralded: it does not always succeed, and its success or failure raises a measurable flag. We therefore model the raw link generation on each span as an independent Poisson point process (PPP) of rate $\lambda$. The network is called homogeneous because this rate is the same for all $(i,i+1)$-spans. Raw links cannot be generated on any other spans.

\subsection{Entanglement Decoherence}
For a link with Werner parameter $W$, we define $a=-\tau\log(W/W_0)$ to be the age of the link, where $\tau$ is the decoherence time and $W_0$ is the Werner parameter of a new link (see Appendix~\ref{app:decoherence}). We take $W_0=1$ (see Appendix~\ref{app:generation}). Let $T$ denote the age at which the Werner parameter reaches the cutoff $W_{cut}$. We call this the link lifetime. A link is completely characterized by its span and age. We denote a link spanning $(i,j)$ with age $a$ by $((i,j),a)$. The age increases with time, and when $a>T$, the link is discarded from the repeater chain. While some of our results apply to all regimes of $\lambda$ and $T$ (like \Cref{thm:n2,thm:strictgain,thm:pairtiming}), most of our closed-form results are asymptotic in $\lambda T \to 0$. For a fixed generation rate $\lambda$ and decoherence time $\tau$, a stricter cutoff decreases both $\lambda T$ and $T/\tau$, so this is also the regime in which the linearized distillation model of \Cref{sec:model} is accurate. These asymptotics describe current hardware. For BB84 key distribution, in the asymptotic analysis with one-way postprocessing, a positive key rate requires a bit error rate below $11\%$~\cite{ShorPreskill2000}. A Werner state measured in either basis has error rate $(1-W)/2$, so this requires $W>0.78$, that is $F_{cut}\approx0.835$. With $W_0=1$, the link lifetime is then $T=\tau\log(1/W_{cut})\approx0.25\tau$. In the three-node network of Pompili et al.~\cite{Pompili2021}, each attempt to generate an elementary link succeeds with probability about $5\times10^{-5}$ and takes $4$ $\mu$s, so heralded links arrive approximately as a Poisson process of rate $\lambda\approx12$ Hz. Their memory qubit dephases on a time scale of $\tau\approx11.6$ ms, which gives $T\approx2.9$ ms and $\lambda T\approx0.03$. In the network of Knaut et al.~\cite{Knaut2024}, electron--electron links are generated at about $1$ Hz, and the electron spins have a coherence time of about $130$ $\mu$s, which gives $T\approx32$ $\mu$s and $\lambda T\approx3\times10^{-5}$. Both lie well inside the regime $\lambda T\to0$. These values are illustrative: they combine the measured rates and coherence times with $W_0=1$, whereas the raw fidelities in both experiments are below $0.9$, which shortens $T$ further. 

\subsection{Entanglement Swapping}
Suppose we have two links $((i,j),a)$ and $((j,k),b)$. Then the repeater at node $j$ can perform a local operation called swapping to replace these links with a single link $((i,k),a+b)$. Ages add under swapping because the Werner parameters multiply (see Appendix~\ref{app:swapping}). We sometimes call this a $[j-i,k-j]$ swap to indicate the lengths of the spans of the constituent links when the nodes themselves are not important. If $a+b>T$, the link is immediately discarded. Since the age of a link is always known after its arrival, no reasonable policy performs a swap that yields a link of age more than $T$.

We define the Swap-ASAP policy in \Cref{alg:swapasap}. Each node uses only the links that it holds, and the two end nodes of a link resolve conflicts over that link between themselves, so the policy is local. \Cref{alg:swapasapfull} in Appendix~\ref{app:pseudocode} gives the full pseudocode, including how conflicts are resolved.
\begin{algorithm}[t]
\caption{Swap-ASAP}\label{alg:swapasap}
\begin{algorithmic}[1]
\Require Chain $[n]$, link lifetime $T$
\Loop
 \State Advance time to the next event, increasing the age of every stored link by the elapsed time
 \State On an arrival on span $(i,i+1)$, store the link $((i,i+1),0)$, and discard every stored link of age $T$
 \While{some node $j$ holds links $((i,j),a)$ and $((j,k),b)$ with $a+b<T$}
  \State Each such node swaps its pair with the largest $a+b$; a link claimed by both its end nodes goes to the larger $a+b$
  \State Deliver every output that spans $(0,n)$
 \EndWhile
\EndLoop
\end{algorithmic}
\end{algorithm}
The rate achieved by this policy on a chain of length $n$ is denoted by $R_n^{\ASAP}$. In \Cref{alg:swapasap}, we pair the oldest eligible links, which is a natural choice. A different choice could affect the rate and how it interacts with entanglement distillation.

\subsection{Entanglement Distillation}
Suppose we have two links $((i,j),a)$ and $((i,j),b)$. Then these links can be distilled to produce the link $((i,j),(a+b)/3)$. This happens with success probability $1$. A few simple consequences follow from this model. Without loss of generality, assume $a\leq b$. If $(a+b)/3\geq a$, distillation is not useful, because even discarding the link of age $b$ retains the link of age $a$, which is no older than $(a+b)/3$. Hence distillation is useful only if $b<2a$. For pedagogical clarity, we say distill at $T$ to mean distill just before expiry. In hardware, this would be implemented via a small threshold of time before the cutoff.

This rule approximates the recurrence protocol of Bennett et al. \cite{Bennett1996}. With $W_0=1$, the links have Werner parameters $e^{-a/\tau}$ and $e^{-b/\tau}$, and the protocol produces a link of age
\begin{align}\label{eq:true-distill}
 D(a,b)=-\tau\log\frac{4e^{-(a+b)/\tau}+e^{-a/\tau}+e^{-b/\tau}}{3\bigl(1+e^{-(a+b)/\tau}\bigr)}
\end{align}
with success probability $p_D(a,b)=(1+e^{-(a+b)/\tau})/2$. We refer to Appendix~\ref{app:distillation} for more details. This expression is highly nonlinear, and it is not amenable to the age abstraction that swapping allows. However, in the high-fidelity regime, where $T$ is small relative to $\tau$, it is approximated well by the linear rule. We discuss the approximation error below.

\begin{figure}[t]
\centering
\caption{Linearized distillation rule. (a) Contours of the true distilled age $D(a,b)$ (solid) and of the linearized distilled age $(a+b)/3$ (dashed). (b) Relative error $|D(a,b)-(a+b)/3|/D(a,b)$. The error is small in the bottom-left corner, where both input ages are small relative to $\tau$.}
\label{fig:approx}
\end{figure}

\begin{restatable}{proposition}{propApprox}\label[proposition]{prop:approx}
For all $a,b\geq0$, the distilled age and the success probability of the recurrence protocol satisfy
\begin{align}\label{eq:approx}
 \left|D(a,b)-\frac{a+b}{3}\right|\leq\frac{(a+b)^2}{4\tau}, \quad \text{ and } \quad 0\leq1-p_D(a,b)\leq\frac{a+b}{2\tau}.
\end{align}
\end{restatable}
\begin{proof}[Proof sketch.]
We write $D(a,b)$ as a difference of two log-sum-exp functions of the scaled ages and expand to second order. The first-order term is exactly $(a+b)/3$, and the second derivative of a log-sum-exp is a variance, which is bounded by the squared range of the ages. This gives the quadratic error bound, and the bound on $p_D$ follows from $1-e^{-x}\leq x$.
We prove \Cref{prop:approx} in Appendix~\ref{app:proof:prop:approx}.
\end{proof}

Since both input ages are at most $T$, the error in the distilled age is at most $T^2/\tau$. Hence, in the regime where $T$ is small relative to $\tau$, the model becomes increasingly accurate. In \Cref{fig:approx}, we plot the output age of the distillation as a heatmap against the ages of the constituent links relative to $\tau$. This regime is represented by the bottom-left corner, where both ages are small. In the right panel, we observe that the error is small in this region. For the cutoff $F_{cut}\approx0.835$ required by BB84, $T\approx0.25\tau$, and over all input ages up to $T$ the relative error is at most $12\%$ and about $6\%$ on average over $[0,T]^2$. The success probability $p_D(T,T)$ is then about $0.80$, which the linearized model sets to one. We start with the simplest application of this model: distillation in an $n=2$ repeater chain.

\section{Distillation in an $n=2$ chain}\label{sec:gain}
An $n=2$ homogeneous quantum repeater chain is the building block of longer chains. Under Swap-ASAP, at most one span contains links at any point in time, because arrivals on the opposite span are immediately swapped and delivered. For $n=2$, Swap-ASAP is the optimal policy among those that do not use distillation. This is intuitive, because waiting when a swap is possible gives no gain over delivering a link immediately.

We call a chain empty if no span in the chain contains a link at that time. If a chain is not empty, it is called busy. The chain alternates between being empty and being busy.

\subsection{Swap-ASAP rate for $n=2$}
Below, we characterize the rate of Swap-ASAP for the $n=2$ chain.

\begin{restatable}{theorem}{thmNTwo}\label{thm:n2}
Let $n=2$. Then Swap-ASAP achieves the rate
\begin{align}\label{eq:n2}
 R_2^{\ASAP}=\frac{2\lambda^2T}{1+2\lambda T}.
\end{align}
Moreover, the age of a delivered link is uniformly distributed on $(0,T)$, the mean busy period is $T$, and among policies without distillation, Swap-ASAP maximizes the number of deliveries on every sample path.
\end{restatable}
\begin{proof}[Proof sketch.]
At most one span holds links, so the age of the oldest stored link is a one-dimensional process. Equating its rates of upcrossing and downcrossing each level shows that its stationary density is constant, which gives the rate and, by PASTA, the uniform delivered age. Sample-path optimality follows from an exchange argument: any feasible matching of arrivals can be rearranged to contain the earliest match made by Swap-ASAP.
We prove \Cref{thm:n2} in Appendix~\ref{app:proof:thm:n2}.
\end{proof}

\Cref{thm:n2} can be understood intuitively as follows. $T$ is the cutoff time after which links are discarded, and $2\lambda$ is the rate at which links enter the chain, because the arrival process on either span is (an independent) Poisson with rate $\lambda$. Hence the rate is $\lambda$ scaled by the factor $T/(T+\frac{1}{2\lambda})$. As $T\to\infty$, the rate tends to $\lambda$. The age distribution of the delivered link is the same as that of the oldest link, because swaps are instantaneous. By PASTA, an arrival on the opposite span sees the stationary age of the oldest stored link, whose density is constant on $(0,T)$. Hence the delivered age is uniform.

\subsection{Distill-at-Expiry is better than Swap-ASAP}

Consider two links of ages $a$ and $b$ on the same span. Suppose that we distill immediately and then wait for a time $u$. The age of the resulting link is $(a+b)/3+u$. Suppose instead that we wait for the same time $u$ and then distill. The resulting age is $(a+u+b+u)/3=(a+b)/3+2u/3<(a+b)/3+u$. This shows that delaying distillation always reduces the age of the distilled link. In reality, this is not necessarily true, because the probability of successful distillation also decreases with the ages of the constituent links. This could make it worse to distill late in some regimes. However, as we show in \Cref{sec:onesidedsetup}, under bounds on the rate $\lambda$ in terms of the distillation success probability, the insights that we obtain for the linearized model also hold in reality.

Further, the above analysis only compares the age of a distilled link when we distill immediately and when we distill as late as possible. However, distillation is always followed by an eventual swap, because the purpose of the policy is to extend the span of links. Waiting provides an improvement of $(a+b)/3+u-((a+b)/3+2u/3)=u/3$ in the age of that link, but the link on the adjacent span also ages by $u$ in this time. Hence the age sum of the distillate and its partner grows by $5u/3$, which can make the pair ineligible for swapping. Hence our distillation model does not reduce to a trivial insight.

Motivated by the above discussion, we define the Distill-at-Expiry policy. It acts as Swap-ASAP, except that when a stored link reaches age $T$, it is distilled with the oldest other link on its span if that link has age above $T/2$, and discarded otherwise. The threshold follows from the utility of distillation: $(a+T)/3<a$ if and only if $a>T/2$, and if $(a+T)/3\geq a$, keeping the link of age $a$ and discarding the link of age $T$ retains a link that is at least as young. \Cref{alg:dae} in Appendix~\ref{app:pseudocode} gives the pseudocode. The rate achieved by this policy on a chain of length $n$ is denoted by $R_n^{\mathrm{exp}}$.

The following result bounds the gain of Distill-at-Expiry over Swap-ASAP from below at every load $\lambda T$. It also gives an upper bound for $\lambda T<1/4$ and a looser upper bound for all $\lambda T$.

\begin{restatable}{theorem}{thmStrictGain}\label{thm:strictgain}
For every $\lambda,T>0$, let $\Delta=\frac{\lambda T^2}{12}e^{-3\lambda T}$. Recall that $R_2^*$ is the supremum over the rates of all possible policies. Then the gain of Distill-at-Expiry over Swap-ASAP satisfies
\begin{align}\label{eq:gainbounds}
 R_2^*-R_2^{\ASAP}\geq R_2^{\mathrm{exp}}-R_2^{\ASAP}\geq\frac{2\lambda^2\Delta}{(1+2\lambda T)\bigl(1+2\lambda(T+\Delta)\bigr)}.
\end{align}
For $0<\lambda T<1/4$, the rate $R_2^*$ of the optimal policy, which may use distillation, satisfies
\begin{align}\label{eq:sparseupper}
 R_2^*-R_2^{\ASAP}\leq\frac{2\lambda}{3}\Bigl[1-(1-4\lambda T)\bigl(e^{-4\lambda T}+8\lambda Te^{-8\lambda T}\bigr)\Bigr].
\end{align}
A looser bound that holds for all $\lambda T$ is
\begin{align}\label{eq:densebound}
 R_2^*-R_2^{\ASAP}\leq\frac{\lambda}{1+2\lambda T}, \quad \text{ and }\quad \frac{R_2^*-R_2^{\ASAP}}{R_2^{\ASAP}}\leq\frac{1}{2\lambda T}.
\end{align}
\end{restatable}
\begin{proof}[Proof sketch.]
For the lower bound, we couple the two policies and show that distilling at expiry never shortens a busy period, and lengthens it on an explicit event of positive probability, which gives $\Delta$. For the upper bound, we dominate the chain by an M/D/1 workload, so that all ancestors of a delivery arrive in one busy period of the queue. A delivery gained by distillation needs at least three arrivals, so the Borel distribution of the number of arrivals in a busy period bounds the gain.
We prove \Cref{thm:strictgain} in Appendix~\ref{app:proof:thm:strictgain}.
\end{proof}

\begin{figure}[t]
\centering
\includegraphics[width=\textwidth]{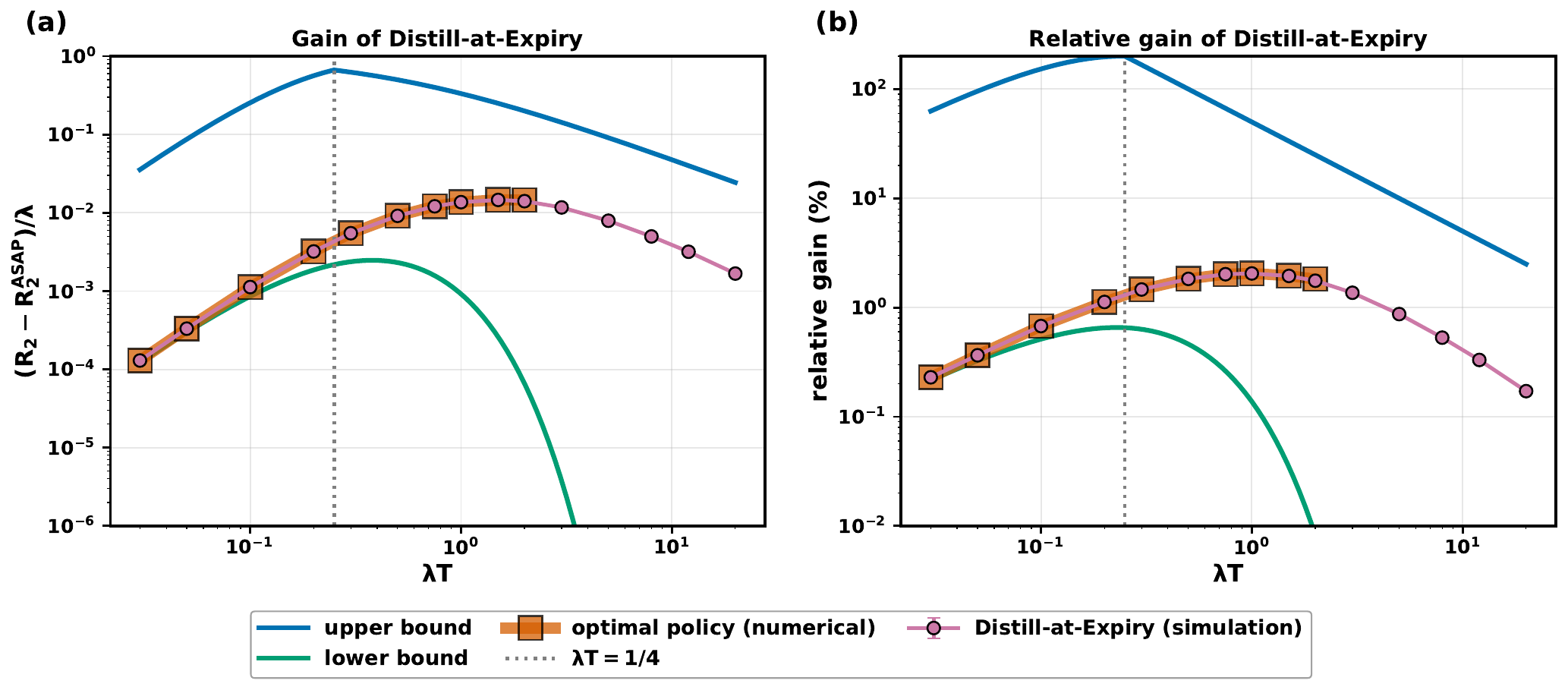}
\caption{Gain of Distill-at-Expiry over Swap-ASAP for $n=2$. (a) Absolute and (b) relative gain. The simulated gain of Distill-at-Expiry is compared with the gain of the optimal policy, computed by solving an MDP up to $\lambda T=2$, and with the lower and upper bounds of \Cref{thm:strictgain}. The dotted vertical line marks $\lambda T=1/4$, below which the upper bound~\eqref{eq:sparseupper} holds. The lower bound is tight in the high fidelity regime, and the gain is largest at intermediate loads.}
\label{fig:gain}
\end{figure}

In \Cref{fig:gain}, we plot the gain of the Distill-at-Expiry policy over Swap-ASAP, together with the upper and lower bounds derived in \Cref{thm:strictgain}. The lower bound is asymptotically tight in the high fidelity regime. At $\lambda T\approx0.03$, the operating point of current hardware~\cite{Pompili2021}, the lower bound is within $8\%$ of the simulated gain. The dotted vertical line marks $\lambda T=1/4$. The upper bound is not tight, but it follows the trend of the gain across $\lambda T$. We also plot the gain of the optimal policy for $n=2$ up to $\lambda T=2$, computed by solving an MDP, to compare Distill-at-Expiry with it. For higher $\lambda T$, the MDP becomes intractable. In the discretized MDP, Distill-at-Expiry is nearly optimal, and we prove its asymptotic optimality in the high fidelity regime in \Cref{thm:sparsegain}.

First, we discuss when we should expect this gain to be large. Suppose that $T=1$ and that the $(0,1)$-span receives arrivals at $t=0$ and at $t=0.2$. We wait for an arrival on the opposite span to swap. If there is no arrival on the $(1,2)$-span, both stored links expire and the chain becomes empty at $t=1.2$. Distill-at-Expiry waits until $t=1$, when the first link expires. Until this time, both links are available on $(0,1)$, so any arrival on the $(1,2)$-span can be used for a swap, and in the best case two arrivals lead to two delivered links.

When we distill, we obtain a link of age $(1+0.8)/3=0.6$, which allows us to wait for a $(1,2)$-span arrival until $t=1+0.4=1.4$. If we distilled earlier, say at $t=0.7$, we would lose out on two counts:
\begin{itemize}
    \item The resulting age would be $(0.7+0.5)/3=0.4$, and hence we could only wait until $t=0.7+0.6=1.3$.
    \item Suppose two links on the $(1,2)$-span arrive in $[0.7,1]$. Waiting would allow us to swap both and deliver two links, whereas after distilling we have only one link on $(0,1)$.
\end{itemize}
Hence we expect Distill-at-Expiry to be optimal in the high fidelity regime.

The longer lifetime due to distillation is especially useful when arrivals on the $(1,2)$-span are infrequent. The lifetime is also longer when the arrivals on $(0,1)$ are more closely spaced, which happens when the arrival rate on the $(0,1)$-span is high. However, the chain is homogeneous, so the arrival rate is the same on all spans. Hence there is an intermediate load $\lambda T$ at which this policy yields the largest gain, as can be seen clearly in \Cref{fig:gain}.

This discussion also suggests a greater role for distillation in inhomogeneous networks, which we leave to future work.

We formalize the above intuition by showing that Distill-at-Expiry is asymptotically optimal.

\begin{restatable}{theorem}{thmSparseGain}\label{thm:sparsegain}
In the high fidelity regime, the gains of the optimal policy and of Distill-at-Expiry over Swap-ASAP have the same leading-order term:
\begin{align}\label{eq:exp-leading}
 \lim_{\lambda T\to0}\frac{R_2^*-R_2^{\ASAP}}{\lambda(\lambda T)^2}=\lim_{\lambda T\to0}\frac{R_2^{\mathrm{exp}}-R_2^{\ASAP}}{\lambda(\lambda T)^2}=\frac16.
\end{align}
Consequently, the relative gain of the optimal policy satisfies
\begin{align}\label{eq:optimalorder}
 \lim_{\lambda T\to0}\frac{R_2^*-R_2^{\ASAP}}{R_2^{\ASAP}\cdot\lambda T}=\frac{1}{12}.
\end{align}
\end{restatable}
\begin{proof}[Proof sketch.]
In the high fidelity regime, only busy periods with exactly three arrivals contribute to leading order, since larger busy periods are rarer by a further factor of $\lambda T$. In such a busy period, an extra delivery is possible only for two arrivals on one span followed by one on the other, in a triangle of arrival times of area $T^2/12$. Distill-at-Expiry captures every point of this triangle, so its gain matches the upper bound to leading order.
We prove \Cref{thm:sparsegain} in Appendix~\ref{app:proof:thm:sparsegain}.
\end{proof}

\section{Swap-ASAP on long repeater chains}\label{sec:long}
We now consider longer repeater chains. The general question in this setting would be to find the optimal policy with distillation. However we restrict ourselves to answering a simpler question. Since Swap-ASAP is a widely used non-distillation policy, where (in the chain) can distillation potentially help improve the rate? To decide this, we first ask where the majority of deliveries of Swap-ASAP come from. In this section, we obtain the rate of Swap-ASAP on chains of arbitrary length in closed form in the high fidelity regime, together with the location of the final swap and the age of the delivered link. Our analysis groups the arrivals into clusters, which are maximal sequences of arrivals separated by gaps shorter than $T$. A gap of length $T$ empties the chain, so clusters evolve independently. In Appendix~\ref{app:proof:thm:split}, we write the rate as a convergent series over the number of arrivals in a cluster, with an explicit truncation error (\Cref{thm:series}). In the high fidelity regime, only clusters with exactly $n$ arrivals, one on each span, contribute to leading order.

\subsection{Rate follows Catalan numbers}

Below, we show that the coefficient of the leading-order term is closely related to the $n$th Catalan number \cite{Stanley2015}. Catalan numbers are natural objects that appear in many counting problems. We show below that they also appear in the rate.

\begin{restatable}{theorem}{thmSplit}\label{thm:split}
Let $C_n=\frac{1}{n+1}\binom{2n}{n}$ be the $n$th Catalan number, and let $R_n^i$ be the rate of deliveries on a chain of length $n$ whose final swap is at node $i$. For each fixed $n\geq2$, the Swap-ASAP rate satisfies
\begin{align}\label{eq:catalan-rate}
 \lim_{\lambda T\to0}\frac{R_n^{\ASAP}}{\lambda(\lambda T)^{n-1}}=\frac{C_n}{(n-1)!}.
\end{align}
For $n\geq3$, the fraction of deliveries whose final swap joins an elementary link to the rest of the chain satisfies
\begin{align}\label{eq:ends}
 \lim_{\lambda T\to0}\frac{R_n^1+R_n^{n-1}}{R_n^{\ASAP}}=\frac{2\bigl\{C_{n-1}+C_{n-2}\bigl(1-2^{-(n-2)}\bigr)\bigr\}}{C_n},
\end{align}
and the right-hand side tends to $5/8$ as $n\to\infty$. For $n=2m$, the corresponding limit of the balanced fraction $R_{2m}^m/R_{2m}^{\ASAP}$ tends to zero as $m\to\infty$. Moreover, for every final swap location $i$, the delivered age $A$ satisfies
\begin{align}\label{eq:age-law}
 \lim_{\lambda T\to0}\Pp(A\leq a\mid i)=\left(\frac{a}{T}\right)^{n-1}\quad \text{ for } \quad 0\leq a\leq T.
\end{align}
\end{restatable}

\begin{proof}[Proof sketch.]
Only clusters with exactly $n$ arrivals, one on each span, contribute to leading order (\Cref{thm:series}). In such a cluster, Swap-ASAP collapses each run of occupied spans into one link, so the delivered age is the integral over time of the number of runs. Conditioning on the last arrival splits the chain into two independent sub-chains, so the volume of accepted arrival times satisfies the Catalan recursion, which gives~\eqref{eq:catalan-rate}. The same decomposition splits the delivered age between the two sub-chains by a Beta-distributed fraction. This fraction determines the location of the final swap and is independent of the total age, which gives the fractions and the age law.
We prove \Cref{thm:split} in Appendix~\ref{app:proof:thm:split}.
\end{proof}

We briefly explain why Catalan numbers appear here. Assume that there are exactly $n$ arrivals, one on each span. The delivered link determines a binary tree with one node per arrival: the last arrival is the root, and the arrivals to its left and to its right form its left and right subtrees, defined recursively in the same way. Every such tree corresponds to a feasible order of swaps, and since all these swaps are eligible in the high fidelity regime, every tree is permissible. Hence the number of possible swap orders is the number of binary trees with $n$ nodes, which is the $n$th Catalan number. The largest terms in the recursion for $C_n$ are $C_0C_{n-1}$ and $C_{n-1}C_0$, which explains why imbalanced swaps contribute the most.

\begin{figure}[t]
\centering
\includegraphics[width=0.9\textwidth]{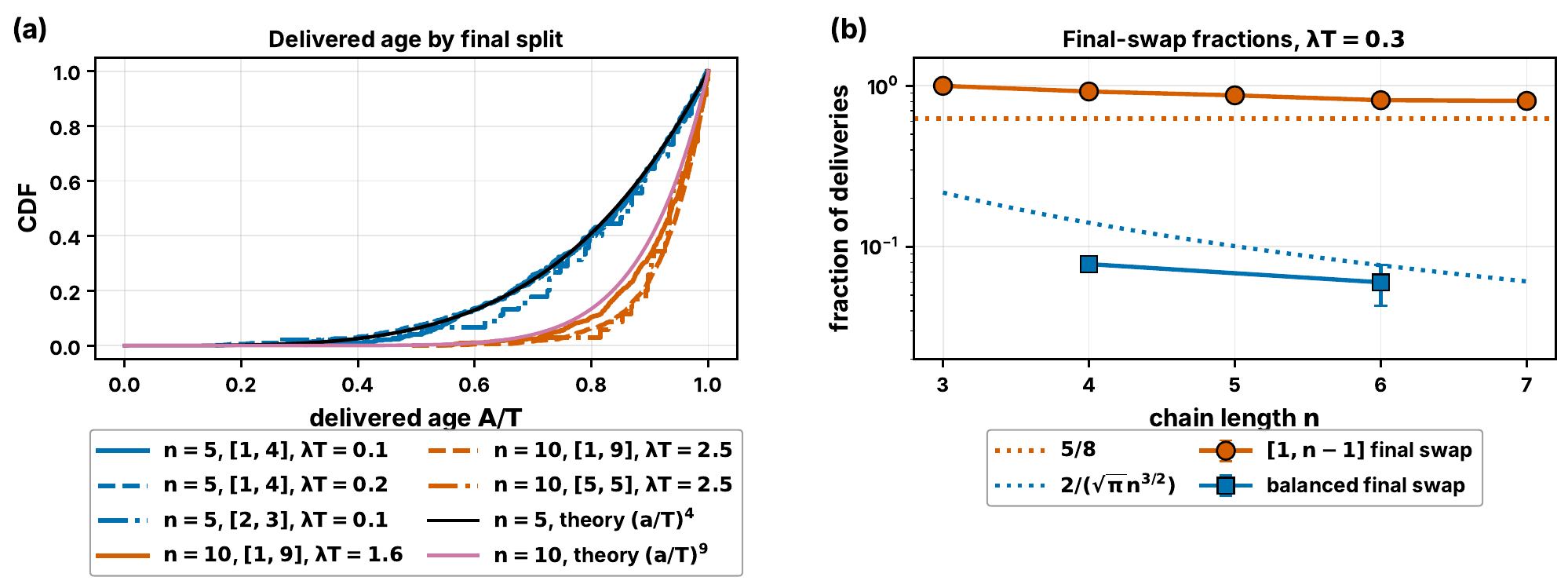}
\caption{Swap-ASAP on long chains. (a) Delivered-age distributions conditioned on the final swap, for imbalanced and balanced final swaps and two loads, against $(a/T)^{n-1}$; the distribution does not depend on the location of the final swap and concentrates near the cutoff. (b) Simulated fractions of imbalanced $[1,n-1]$ and balanced final swaps at $\lambda T=0.3$, with the limit $5/8$ and the decay $2/(\sqrt{\pi}n^{3/2})$ of~\eqref{eq:middle} (dotted).}
\label{fig:split}
\end{figure}

In \Cref{fig:split}(a), the age distribution of a delivered link does not depend on the location of the final swap, and it concentrates near the cutoff, more quickly for longer chains. Hence the final swap typically joins two links whose ages sum to nearly $T$, so that the swap is close to infeasible. This is the regime in which the timing of distillation at a $[1,n-1]$ swap decides whether the swap happens at all, which we study in \Cref{sec:onesidedsetup}. In \Cref{fig:split}(b), the fraction of $[1,n-1]$ final swaps stays above $5/8$ at $\lambda T=0.3$ for every simulated chain length, while the fraction of balanced final swaps is below $10\%$.

\section{Distillation at a {$[1,n-1]$} swap}\label{sec:onesidedsetup}
Motivated by the analysis in the previous section, we focus on a $[1,n-1]$ swap. Optimizing the policy at such swaps can have a significant impact on the overall delivery rate, since they account for a large fraction of successful deliveries, particularly in longer chains. 

Specifically, consider a node at which a link spanning $(1,n)$ is to be swapped with a link spanning $(0,1)$. New elementary links arrive on $(0,1)$ according to a Poisson process of rate $\lambda$, each with age zero; by the strong Markov property, the same arrival process applies after any stopping time. We consider a state in which one side of the swap holds two links of ages $a \leq b < T$, which may be distilled, while the other side holds a single link of age $s$. These objectives concern the selected links only. We evaluate the resulting rules on a full chain in \Cref{sec:ablation}.
\subsection{Optimal policy for the span of length $1$}
One link on the span $(1,n)$ is stored with age $s$, so that a partner of age $c$ can be swapped with it exactly when $c<T-s$, and the span $(0,1)$ holds two stored links of ages $a\leq b$. The objective is the probability that the long link is extended before it expires. We do not consider maximizing the expected number of swaps because the arrival process of links in a $(1,n)$-span is analytically intractable.
The policy is outlined in \Cref{alg:elemside}. We swap whenever possible. If distillation makes the stored links swappable, we distill \textit{immediately}. If this is not possible, we simply wait for a new arrival.

\begin{algorithm}[t]
\caption{Short-side policy}\label{alg:elemside}
\begin{algorithmic}[1]
\Require $(1,n)$ link of age $s$; stored $(0,1)$ links of ages $a\leq b$
\If{$a<T-s$}
 \State Swap the long link with a stored link of age less than $T-s$
\ElsIf{$a+b<3(T-s)$}
 \State Distill the two stored links immediately and swap the long link with the output
\Else
 \State Swap the long link with the first new arrival before it expires
\EndIf
\end{algorithmic}
\end{algorithm}

Any distillation time $u<(3T-3s-a-b)/5$ makes the distillate swappable, so each such time extends the long link with probability one. Among these, distilling immediately minimizes the expected age of the extended link when $\lambda T<5/3$. Indeed, a new arrival before time $u$ gives the extended link age $s+t$ at arrival time $t$, whereas distilling at $u$ gives age $s+(a+b)/3+5u/3$, so the expected age $A(u)$ satisfies
\begin{align*}
 \frac{d}{du}\E A(u)=e^{-\lambda u}\Bigl[\frac53-\lambda\frac{a+b+2u}{3}\Bigr],
\end{align*}
which is positive since $(a+b+2u)/3<T$. A waiting distillate ages at rate $5/3$, while in the high fidelity regime a new arrival is unlikely.

\subsection{Optimal policy for the span of length $n-1$}
Two links on the span $(1,n)$ are stored with ages $a\leq b<T$, and the span $(0,1)$ holds one stored link of age $s$. The long links have remaining lifetimes $T-b$ and $T-a$, and the $(0,1)$ link can be swapped with a long link of age $c$ exactly when $c<T-s$. If no $(0,1)$ link is stored, we set $s=T$. The objective to maximize is the expected number of swaps involving the two long links.

If the $(0,1)$ link is suitable for swapping with neither long link, three plans are available. 1. Distilling the two long links at time $v$ produces a link of age $(a+b+2v)/3$, which fits the $(0,1)$ link, now of age $s+v$, exactly when $v<(3T-3s-a-b)/5$. Distilling just before
\begin{align*}
 \tau_e=\min\Bigl\{T-b,\frac{3T-3s-a-b}{5}\Bigr\}
\end{align*}
and swapping the output with the $(0,1)$ link turns the pair into one certain swap. 2. Distilling when the older link expires extends the lifetime of the younger link. 3. Retaining both links keeps the possibility of two swaps with new arrivals. The improvements of the first two plans over retaining both links respectively are
\begin{align}
 \Delta_e&=e^{-\lambda(T-b)}-e^{-\lambda\tau_e}+\bigl(1+\lambda(T-b-\tau_e)\bigr)e^{-\lambda(T-a)},\label{eq:delta-e}\\
 \Delta_f&=e^{-\lambda(T-a)}\Bigl(1-e^{-\lambda(T-2b+2a)/3}\Bigr),\label{eq:delta-f}
\end{align}
where $\Delta_e$ is available only if $a+b+3s<3T$ and $\Delta_f$ only if $b-a<T/2$. Intuitively, $\Delta_e$ is the gain when we distill earlier than the expiry of the older link because this makes it possible to swap with a link on the other side - we should do this when the rate $\lambda$ is low. $\Delta_f$ is the gain when we distill at the expiry of the older link because we extend the lifetime by a larger amount - we should do this when $\lambda$ is high. We show this formally in \Cref{thm:pairregimes}.

Combining our findings above, we design the policy that maximizes the expected number of delivered swaps in \Cref{alg:longside}. The algorithm prioritizes swapping if available. If swapping is not an option, we distill as late as possible until either the distilled link can be swapped with the $(0, 1)$ link or at the expiry of the older link if the two ages are less than $T/2$ apart. The latter extends the life of the link in the hope of a new arrival on the short side. If none of these are possible, we simply wait for a fresh arrival.

\begin{algorithm}[t]
\caption{Long-side policy}\label{alg:longside}
\begin{algorithmic}[1]
\Require $(1,n)$ links of ages $a\leq b$; stored $(0,1)$ link of age $s$
\If{$b<T-s$}
 \State Swap the $(0,1)$ link with the long link of age $b$; swap the other long link with the first new arrival
\ElsIf{$a<T-s$}
 \State Swap the $(0,1)$ link with the long link of age $a$; swap the other long link with the first new arrival
\Else
 \State $\Delta^\star\gets\max\{0,\Delta_e,\Delta_f\}$
 \State Swap the older stored long link with each new arrival, until a planned time $v$, where $v=\tau_e$ if $\Delta^\star=\Delta_e$ and $v=T-b$ otherwise
 \If{no new arrival occurred before $v$}
  \If{$\Delta^\star=\Delta_e$}
   \State Distill the two long links just before $\tau_e$ and swap the output with the $(0,1)$ link
  \ElsIf{$\Delta^\star=\Delta_f$}
   \State Distill the two long links at time $T-b$; swap the output with the first new arrival
  \Else
   \State Discard the older long link at time $T-b$; swap the younger with the first new arrival
  \EndIf
 \EndIf
\EndIf
\end{algorithmic}
\end{algorithm}

Notice that while \Cref{alg:longside} requires us to delay distillation as late as possible, \Cref{alg:elemside} encourages immediate distillation. On the long side, the two stored links can each be swapped, so while both are stored, a new arrival yields a swap and two arrivals yield two. Distilling forfeits this possibility, and waiting is almost free: the distillate's age $(a+b+2v)/3$ grows at rate $2/3$, so a later distillation produces a link that expires later. Hence it is best to wait until the last moment at which distillation is still useful, which is either the expiration of the older link or the last time at which the distillate can be swapped with the $(0,1)$ link. On the short side, there is a single long link and at most one swap, so waiting buys nothing beyond the chance of a new arrival. Meanwhile, the distillate and the long link age together at rate $5/3$, so the window in which they can be swapped closes quickly. In the high fidelity regime a new arrival is unlikely, so it is best to distill immediately.

\begin{restatable}{theorem}{thmPairTiming}\label{thm:pairtiming}
\Cref{alg:longside} maximizes the expected number of swaps involving the long links, and \Cref{alg:elemside} maximizes the probability of extending the long link. Over the best policy without distillation, the largest improvements that distillation gives in these two objectives are, respectively,
\begin{align}
 &\ind\{a+s\geq T\}\cdot\max\{0,\Delta_e,\Delta_f\},\label{eq:longside-gains}\\
 &e^{-\lambda(T-s)}\cdot\ind\{a+b<3(T-s)\leq3a\}.\label{eq:longgain}
\end{align}
\end{restatable}
\begin{proof}[Proof sketch.]
If the $(0,1)$ link fits a long link, swapping immediately is optimal and distillation cannot add a swap. Otherwise, an arrival is always matched with the older long link, so a policy reduces to a planned distillation time used if no arrival has come by then. Its improvement over retention, $e^{-\lambda v}(R(v)-K_v)$, increases in $v$ for both plans, which gives the times $\tau_e$ and $T-b$. On the short side, every distillation that makes the link swappable succeeds with probability one, so distilling immediately is optimal.
We prove \Cref{thm:pairtiming} in Appendix~\ref{app:proof:thm:pairtiming}.
\end{proof}

While we have shown that the above policies are optimal, we have not shown in which regimes $\Delta_e$ exceeds $\Delta_f$. Knowing these regimes helps in designing concrete distillation interventions. The following result describes them in terms of the ages $a$, $b$ and $s$. It shows when the optimal policy distills at the expiration time $T-b$ of the older link, and when it distills earlier, at $\tau_e<T-b$.

\begin{restatable}{corollary}{corPairRegimes}\label[corollary]{thm:pairregimes}
Suppose $a+s\geq T$, so that the $(0,1)$ link can be swapped with neither long link.
\begin{enumerate}
\item If $a+b+3s\geq3T$, no distillate can be swapped with the $(0,1)$ link. At every $\lambda$, the optimal policy distills at $T-b$ if $b-a<T/2$, and does not distill otherwise.
\item If $a+b+3s<3T$ and $4b\geq2T+a+3s$, then $\tau_e=T-b$. At every $\lambda$, the optimal policy distills at $T-b$ and swaps the output with the $(0,1)$ link.
\item If $a+b+3s<3T$ and $4b<2T+a+3s$, then $\tau_e<T-b$, and there is a threshold $\lambda_e>0$ such that the optimal policy distills just before $\tau_e$ and swaps the output with the $(0,1)$ link if $\lambda<\lambda_e$. If $\lambda>\lambda_e$, it acts as in item 1.
\end{enumerate}
\end{restatable}
\begin{proof}[Proof sketch.]
The first two items follow from comparing $\Delta_e$, $\Delta_f$ and $0$ directly. For the third, $e^{\lambda\tau_e}\Delta_e$ and $e^{\lambda\tau_e}(\Delta_e-\Delta_f)$ equal $1$ at $\lambda=0$, tend to $-1$, and are strictly decreasing, so each has a single root. Appendix~\ref{app:proof:thm:pairregimes} also gives explicit bounds on $\lambda_e$.
We prove \Cref{thm:pairregimes} in Appendix~\ref{app:proof:thm:pairregimes}.
\end{proof}

The first claim is analogous to Distill-at-Expiry. For the second claim, the term $4b \geq 2T + a + 3s$ intuitively represents a regime where the older link $b$ on $(1, n)$ is close to expiry compared to the link $s$ on $(0, 1)$. In this regime, the above corollary says we should distill at expiry for all $\lambda$. For the third claim, if the old link is not too close to expiry and $\lambda < \lambda_e$, then $\Delta_e > \Delta_f$. We distill at $\tau_e$ to extend the lifetime by just enough to swap. This is because at low rate we do not expect many new arrivals, so we utilize the existing link. If $\lambda > \lambda_e$, waiting for as late as possible is useful because it is possible that we can use both links to swap and deliver two links. Hence we wait until the expiry of the older link $b$ in this case.

\begin{table}[t]
\caption{Optimal long-side action with $T=1$, below and above the threshold $\lambda_e$ of \Cref{thm:pairregimes}. The $(0,1)$ link has age $s$, and the long links have ages $a\leq b$. Only the rows marked $\dagger$, which have $\tau_e<T-b$, change action at $\lambda_e$.}
\label{tab:regimes}
\small
\begin{tabular}{cccccll}
\toprule
$a$ & $b$ & $s$ & $\tau_e$ & $\lambda_eT$ & Action for $\lambda<\lambda_e$ & Action for $\lambda>\lambda_e$\\
\midrule
$0.1$ & $0.1$ & $0.5$ & -- & -- & Swap with older & Swap with older\\
$0.1$ & $0.5$ & $0.5$ & -- & -- & Swap with younger & Swap with younger\\
$0.1$ & $0.9$ & $0.9$ & -- & -- & Retain both & Retain both\\
$0.1$ & $0.5$ & $0.9$ & -- & -- & Distill at $T-b$ and wait & Distill at $T-b$ and wait\\
$0.9$ & $0.9$ & $0.1$ & $0.10$ & -- & Distill for $(0,1)$ at $T-b$ & Distill for $(0,1)$ at $T-b$\\
$0.5$ & $0.5$ & $0.5$ & $0.10$ & $2.13$ & Distill for $(0,1)$ at $\tau_e$ & Distill at $T-b$\ $\dagger$\\
$0.5$ & $0.9$ & $0.5$ & $0.02$ & $3.22$ & Distill for $(0,1)$ at $\tau_e$ & Distill at $T-b$\ $\dagger$\\
$0.1$ & $0.1$ & $0.9$ & $0.02$ & $1.12$ & Distill for $(0,1)$ at $\tau_e$ & Distill at $T-b$\ $\dagger$\\
\bottomrule
\end{tabular}
\end{table}

In \Cref{tab:regimes} we consider various representative regimes of $a$, $b$ and $s$ and outline the optimal policy for the links on the $(1, n)$-span. Distill for $(0, 1)$ means that we distill links of ages $a$ and $b$ and then swap with $s$, whereas Distill and wait means that we distill and wait for a new arrival on $(0,1)$.

\subsection{Comparison with the physical distillation model}

We now ask whether our conclusions are artifacts of the linearized distillation model and therefore fail to reflect the underlying physical process. To address this question, we consider the physical distillation process below. For the long side, we show that our conclusions continue to hold up to a critical rate $\lambda_c$. This critical rate is determined by the probability of successful distillation, which is idealized as unity in our linearized model. In the physical process, however, the success probability decreases with the ages of the constituent links, and hence waiting until expiry need not always be optimal. For the short side, we show that immediate distillation is optimal. This conclusion also stems from the decrease in distillation success probability with link age. Thus, in both cases, the linearized model captures the same qualitative insights as the physical distillation process.

\begin{restatable}{theorem}{thmPhysical}\label{thm:physical}
Suppose that distilling links of ages $a$ and $b$ succeeds with probability $p_D(a,b)$ and produces a link of age $D(a,b)$, as in~\eqref{eq:true-distill}.
\begin{enumerate}
\item On the long side, suppose that no $(0,1)$ link is stored. There is a threshold $\lambda_c\in[0,\infty]$ such that distilling the two long links when the older one expires improves on retaining them if and only if $\lambda<\lambda_c$. Moreover, $\lambda_c>0$ if and only if $p_D(T,T-b+a)\cdot\bigl(T-D(T,T-b+a)\bigr)>b-a$, and $\lambda_c<\infty$ if $a<b$.
\item On the short side, suppose that $D(a,b)<T-s\leq a$. Then distilling immediately maximizes the probability of extending the long link, and is strictly better than distilling at any later time. Its improvement over the best policy without distillation is $p_D(a,b)\cdot e^{-\lambda(T-s)}$.
\end{enumerate}
\end{restatable}
\begin{proof}[Proof sketch.]
On the long side, the improvement of distilling at expiry is $e^{-\lambda(T-b)}h(\lambda)$, where $h(0)=0$ and $h'$ changes sign at most once. So $h$ is positive exactly below a single threshold $\lambda_c$, which is positive if and only if $h'(0)>0$. On the short side, distilling at time $u$ succeeds with probability $1-(1-p_D(a+u,b+u))e^{-\lambda(T-s)}$, which strictly decreases in $u$ since the success probability of distillation decreases with the input ages.
We prove \Cref{thm:physical} in Appendix~\ref{app:proof:thm:physical}.
\end{proof}

\subsection{Chain-level ablation}\label{sec:ablation}
The results above optimize the decisions at a single $[1,n-1]$ swap. We now ask whether the key insights developed so far help in policy design. To this end, we combine them into a single policy, which we call Span-Aware-Distillation, and simulate it on an $n=10$ chain. Span-Aware-Distillation applies the decisions of \Cref{sec:onesidedsetup} at every swap of two spans of different lengths, and not only at $[1,n-1]$ swaps. Consider a node $j$ that holds links on two spans of different lengths. As in a $[1,n-1]$ swap, we call the shorter span the short side and the longer span the long side. The policy uses three rules.
\begin{enumerate}
\item \textbf{Short side.} If the two youngest links on the short side cannot be swapped with the youngest link on the long side, but their distillate can, the policy distills them immediately and swaps the distillate, as in \Cref{alg:elemside}.
\item \textbf{Long side.} If the two youngest links on the long side cannot be swapped with the youngest link on the short side, the policy compares $\Delta_e$ and $\Delta_f$ in~\eqref{eq:delta-e} and~\eqref{eq:delta-f}. If $\Delta_e>\max\{0,\Delta_f\}$, it distills them just before $\tau_e$ and swaps the distillate with the short link, as in \Cref{alg:longside}. It evaluates this decision again at every event, since a new arrival may make the distillation unnecessary.
\item \textbf{Expiry.} On spans of length at least $3$, the policy distills an expiring link with the oldest other link on the span if that link has age above $T/2$, as in Distill-at-Expiry. On spans of length $1$ and $2$, it discards expiring links.
\end{enumerate}
After every action, the policy swaps as in \Cref{alg:swapasap}. The first two rules distill only when the distillate is swapped at once, so they never leave an old distillate in the chain. The third rule extends the lifetime of long links, which need many arrivals to build, whereas short links are soon replaced by new ones. In $\Delta_e$ and $\Delta_f$, new links on the short side are assumed to arrive at rate $\lambda$, which is exact only when the short side is a span of length $1$. Each rule uses only the links stored at the node or on the span where it acts, so the policy is local.

\begin{figure}[t]
\centering
\includegraphics[width=\textwidth]{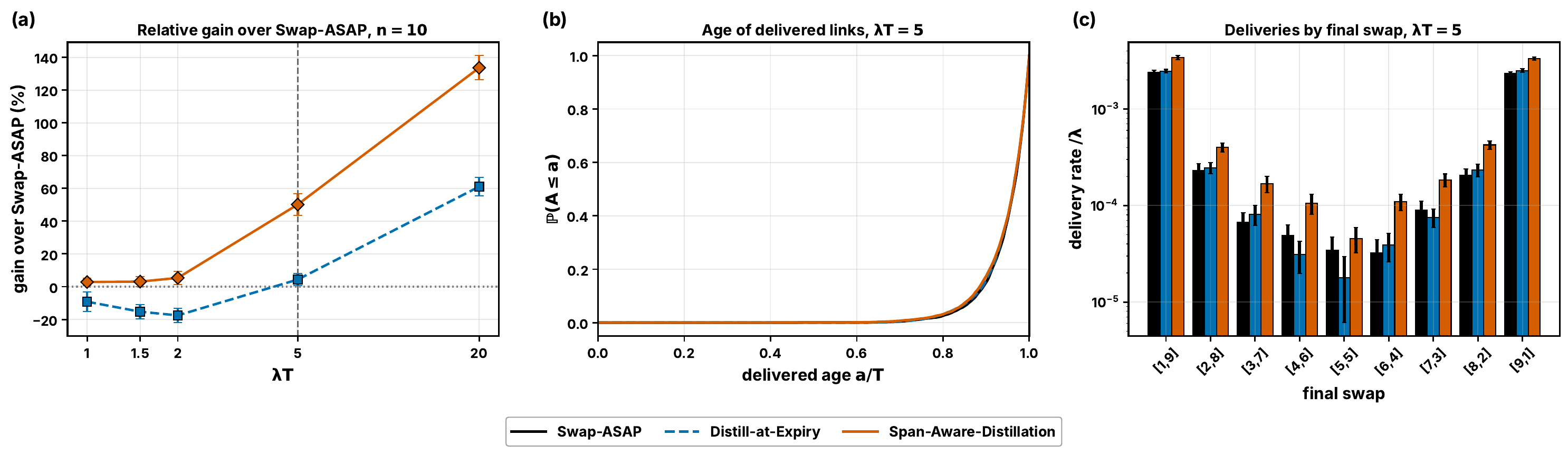}
\caption{Chain-level ablation for $n=10$. (a) Relative gain of Distill-at-Expiry and Span-Aware-Distillation over Swap-ASAP. (b) Distribution of the age of delivered links at $\lambda T=5$ (dashed vertical line in (a)). (c) Delivery rate by the location of the final swap at $\lambda T=5$. Error bars and bands are $95\%$ confidence intervals.}
\label{fig:ablation}
\end{figure}

In \Cref{fig:ablation}(a), we plot the gains of Span-Aware-Distillation and Distill-at-Expiry (as our choice of a baseline distillation policy) over Swap-ASAP. Span-Aware-Distillation improves on Swap-ASAP at every $\lambda T$, and its gain grows from $3\%$ at $\lambda T=1$ to $134\%$ at $\lambda T=20$. In contrast, a naive Distill-at-Expiry loses up to $18\%$ for $\lambda T\leq2$. In \Cref{fig:ablation}(b), the delivered age has nearly the same distribution under all three policies, so Span-Aware-Distillation delivers a higher rate of links at no cost in age. In \Cref{fig:ablation}(c), Span-Aware-Distillation increases the rate of every final swap, and the $[1,9]$ and $[9,1]$ swaps still account for over $80\%$ of the deliveries.

\section{Conclusion and Future Work}
We studied the scheduling of entanglement swaps and distillations in a homogeneous repeater chain in the high fidelity regime, using a linearized distillation model (\Cref{prop:approx}). For an $n=2$ chain, we derived the rate of Swap-ASAP (\Cref{thm:n2}) and showed that Distill-at-Expiry strictly improves on it (\Cref{thm:strictgain}) and is asymptotically optimal in the high fidelity regime (\Cref{thm:sparsegain}). For longer chains, we showed that the leading-order coefficient of the Swap-ASAP rate is $C_n/(n-1)!$, where $C_n$ is the $n$th Catalan number (\Cref{thm:split}). The Catalan structure has a direct consequence for scheduling: imbalanced $[1,n-1]$ swaps account for a fraction of the rate that tends to $5/8$, while balanced swaps account for a vanishing fraction, and the delivered age has the same distribution for every location of the final swap. Motivated by this, we derived the optimal distillation decisions at a $[1,n-1]$ swap (\Cref{thm:pairtiming}). On the long side, distillation should be delayed until the last moment at which it is useful, and on the short side it should be performed immediately; \Cref{thm:pairregimes} identifies which of these actions applies for given link ages. The physical recurrence protocol exhibits the same qualitative behaviour (\Cref{thm:physical}). Finally, we combined these decisions into Span-Aware-Distillation, which improves the rate of a chain of length $10$ by up to $134\%$ over Swap-ASAP (\Cref{sec:ablation}). Together, these insights help design distillation policies: time distillation on each side of an imbalanced swap according to the side's length, and distill a short link only when the distillate can be swapped at once.

Our results have two main limitations. First, most of them are asymptotic in the high fidelity regime, and quantitative guarantees in the moderate fidelity regime remain open. Second, we do not optimize full policies. Instead, we characterize optimal decisions given the links currently stored at a $[1,n-1]$ swap. Natural directions for future work are non-asymptotic analysis in the moderate fidelity regime, full policy optimization over all swap and distillation decisions, and extensions to inhomogeneous chains and general network topologies.

\section*{AI Use Disclosure}
We used Generative AI tools to assist in writing simulation code, generating figures, editing text, and drafting and revising proofs. AI tools were used to improve the technical correctness and drafting of proofs; the authors directed the research completely. For example, an initial guess was validated by simulation using code written by AI. The code was checked by the authors. Subsequent human thought resulted in conjectures which the AI was asked to prove. It was steered constantly to achieve a readable and rigorous proof. All work has been verified, and the authors bear complete responsibility for this work.
\newpage

\appendix

\section{Physical Model}\label{app:physical}
This appendix describes the physical processes that motivate the model of \Cref{sec:model}.

\subsection{Entanglement Generation}\label{app:generation}
Without loss of generality, we assume that the maximally entangled state is the Bell state $\rho^*=\ket{\beta_{00}}\bra{\beta_{00}}$, where
\begin{align*}
    \ket{\beta_{00}}=\frac{1}{\sqrt{2}}(\ket{00}+\ket{11}).
\end{align*}
This is because the Bell states can be transformed into one another by a single local Pauli gate. The entanglement generation process is noisy. Hence the generated states are not maximally entangled, but are Werner states. These are mixtures of the maximally entangled state and a completely decohered state, with weight $W$ on the former, called the Werner parameter. Therefore,
\begin{align*}
    \rho=W\ket{\beta_{00}}\bra{\beta_{00}}+(1-W)\frac{I_4}{4}.
\end{align*}
The fidelity of the state $\rho$ measures its overlap with the maximally entangled state $\ket{\beta_{00}}$ and is defined as
\begin{align*}
    F(\rho,\ket{\beta_{00}})=\bra{\beta_{00}}\rho\ket{\beta_{00}}.
\end{align*}
Hence $F=\bra{\beta_{00}}\rho\ket{\beta_{00}}=W+\frac{1-W}{4}=\frac{1+3W}{4}$. We assume that newly generated links are perfect, $W_0=1$. This is an idealization. If $W_0<1$ and the age is defined as $a=-\tau\log W$, swapping still adds ages, but every elementary link is created with age $-\tau\log W_0>0$. Our results correspond to this initial age being zero.

\subsection{Entanglement Decoherence}\label{app:decoherence}
Over time, the fidelity of a state decreases due to depolarization. We assume an isotropic depolarizing channel, characterized by the Lindblad equation. The decay of the Werner parameter is then given by
\begin{align*}
    \frac{dW}{dt}=-\frac{W}{\tau}.
\end{align*}
Hence $W=W_0e^{-t/\tau}$, and the age $a=-\tau\log(W/W_0)$ increases at unit rate. Links with low fidelity are not useful and are therefore discarded. We call the fidelity below which links are discarded the cutoff fidelity $F_{cut}$. The corresponding cutoff Werner parameter is $W_{cut}=(4F_{cut}-1)/3$, and the link lifetime is $T=\tau\log(W_0/W_{cut})$.

\subsection{Entanglement Swapping}\label{app:swapping}
Swapping is a local operation performed at a repeater that holds two links with adjacent spans. We follow the standard model of entanglement swapping on Werner states \cite{Briegel1998, Dur1999}. The fidelity of the link produced from two links with fidelities $F_1$ and $F_2$ is
\begin{align*}
    F_{swap}=F_1F_2+\frac{(1-F_1)(1-F_2)}{3},
\end{align*}
or equivalently $W_{swap}=W_1W_2$. Hence $-\log W_{swap}=-\log W_1-\log W_2$. With $W_0=1$, this means that the age of the output is the sum of the ages of the inputs.

\subsection{Entanglement Distillation}\label{app:distillation}
We assume that the recurrence protocol of Bennett et al. \cite{Bennett1996} is used, applied to Werner states \cite{Dur2007}. This protocol consumes two links on the same span with fidelities $F_1$ and $F_2$ and produces one link on that span with fidelity (and corresponding Werner parameter)
\begin{align*}
    F_{distill}&=\frac{1}{p_d}\left(\frac{10}{9}F_1F_2-\frac{1}{9}(F_1+F_2)+\frac{1}{9}\right),\\
    W_{distill}&=\frac{4W_1W_2+W_1+W_2}{3(1+W_1W_2)}.
\end{align*}
In the above, $p_d$ is the probability of successful distillation, given by
\begin{align*}
    p_d=\frac{8}{9}F_1F_2-\frac{2}{9}(F_1+F_2)+\frac{5}{9}=\frac{1+W_1W_2}{2}.
\end{align*}
Substituting $W_1=e^{-a/\tau}$ and $W_2=e^{-b/\tau}$ into $W_{distill}$ and $p_d$ gives $D(a,b)=-\tau\log W_{distill}$ in~\eqref{eq:true-distill} and $p_D(a,b)$. The output of a distillation is again a Werner state on the same span, so our model allows the recurrence protocol to be applied repeatedly, including to its own outputs. Our model includes entanglement pumping, which repeatedly distills a stored link with a fresh one. We do not consider block protocols such as hashing.

\section{Pseudocode of the Policies}\label{app:pseudocode}
This appendix gives the full pseudocode of Swap-ASAP and Distill-at-Expiry, which are summarized in \Cref{sec:model,sec:gain}.

\begin{algorithm}[h]
\caption{Swap-ASAP (full pseudocode)}\label{alg:swapasapfull}
\begin{algorithmic}[1]
\Require Chain $[n]$, link lifetime $T$
\State Each node $j$ holds the set $\mathcal{L}_j$ of stored links on spans with end node $j$
\Loop
 \State Advance time to the next event, increasing the age of every stored link by the elapsed time
 \If{the event is an arrival on span $(i,i+1)$}
  \State Add $((i,i+1),0)$ to $\mathcal{L}_i$ and $\mathcal{L}_{i+1}$
 \EndIf
 \State Every node removes its stored links of age $T$ \Comment{expiration}
 \Repeat \Comment{swapping}
  \For{each node $j$}
   \State $\mathcal{E}_j\gets\{(((i,j),a),((j,k),b))\in\mathcal{L}_j^2:a+b<T\}$ \Comment{eligible swaps at node $j$}
   \State If $\mathcal{E}_j\neq\emptyset$, node $j$ proposes the pair in $\mathcal{E}_j$ maximizing $a+b$, breaking ties by maximizing $\max\{a,b\}$
  \EndFor
  \State If a link is proposed by both of its end nodes, the proposal with the larger $a+b$ keeps it, with ties broken in favour of the smaller node index
  \For{each node $j$ whose proposal $(((i,j),a),((j,k),b))$ keeps both of its links}
   \State Remove the two links from the nodes that hold them and form $((i,k),a+b)$
   \State If $(i,k)=(0,n)$, deliver $((0,n),a+b)$; otherwise add it to $\mathcal{L}_i$ and $\mathcal{L}_k$
  \EndFor
 \Until{no node has an eligible swap}
\EndLoop
\end{algorithmic}
\end{algorithm}

\begin{algorithm}[h]
\caption{Distill-at-Expiry}\label{alg:dae}
\begin{algorithmic}[1]
\Require Chain $[n]$, link lifetime $T$
\State Each node $j$ holds the set $\mathcal{L}_j$ of stored links on spans with end node $j$
\Loop
 \State Advance time to the next event, increasing the age of every stored link by the elapsed time
 \If{the event is an arrival on span $(i,i+1)$}
  \State Add $((i,i+1),0)$ to $\mathcal{L}_i$ and $\mathcal{L}_{i+1}$
 \EndIf
 \For{each link $\ell=((i,j),T)$} \Comment{handled by its end nodes $i$ and $j$}
  \State $\mathcal{P}\gets\{((i,j),a)\in\mathcal{L}_i\setminus\{\ell\}:a>T/2\}$ \Comment{useful partners on the same span}
  \If{$\mathcal{P}\neq\emptyset$}
   \State Choose the partner $((i,j),a)\in\mathcal{P}$ of largest age
   \State Remove $\ell$ and the partner from $\mathcal{L}_i$ and $\mathcal{L}_j$
   \State Add $((i,j),(T+a)/3)$ to $\mathcal{L}_i$ and $\mathcal{L}_j$ \Comment{distill}
  \Else
   \State Remove $\ell$ from $\mathcal{L}_i$ and $\mathcal{L}_j$ \Comment{discard}
  \EndIf
 \EndFor
 \State Perform swaps as in the swapping loop of \Cref{alg:swapasapfull}
\EndLoop
\end{algorithmic}
\end{algorithm}

\section{Proofs}\label{app:proofs}
This appendix contains the proofs of the results whose statements appear in the main text, in the order in which they appear. Each result is restated for convenience.

\subsection{Proof of \Cref{prop:approx}}\label{app:proof:prop:approx}
\propApprox*

\begin{proof}
The idea is to view $D(a,b)$ as a function of a scale parameter that shrinks both ages to zero. Its first-order term is exactly the linear rule, and its curvature is a difference of two variances, which is small when the ages are small.

\paragraph{Step 1: A one-parameter family.}
Let $s=(a+b)/\tau$. By~\eqref{eq:true-distill},
\begin{align}\label{eq:D-logs}
 D(a,b)=\tau\cdot\Bigl[\log3+\log\bigl(1+e^{-s}\bigr)-\log\bigl(4e^{-s}+e^{-a/\tau}+e^{-b/\tau}\bigr)\Bigr].
\end{align}
For $u\in[0,1]$, let $f(u)=\log3+\log(1+e^{-us})-\log(4e^{-us}+e^{-ua/\tau}+e^{-ub/\tau})$, so that by~\eqref{eq:D-logs},
\begin{align}\label{eq:D-f}
 D(a,b)=\tau\cdot f(1)\text{, and }f(0)=\log3+\log2-\log6=0.
\end{align}

\paragraph{Step 2: Derivatives of log-sum-exp.}
For positive weights $w_j$ and $\pi_j(u)=w_je^{-uz_j}/\sum_rw_re^{-uz_r}$,
\begin{align}\label{eq:lse}
 \frac{d}{du}\log\sum_jw_je^{-uz_j}=-\sum_j\pi_j(u)z_j\text{, and }\frac{d^2}{du^2}\log\sum_jw_je^{-uz_j}=\sum_j\pi_j(u)z_j^2-\Bigl(\sum_j\pi_j(u)z_j\Bigr)^2.
\end{align}
The two logarithms in $f$ have weights $(1,1)$ on $(0,s)$ and $(4,1,1)$ on $(s,a/\tau,b/\tau)$. Since $a/\tau+b/\tau=s$, the first identity in~\eqref{eq:lse} gives
\begin{align}\label{eq:fprime}
 f'(0)=-\frac{s}{2}+\frac{4s+a/\tau+b/\tau}{6}=\frac{s}{3}.
\end{align}
By the second identity in~\eqref{eq:lse}, $f''(u)$ is a difference of the variances of two distributions supported on $[0,s]$, each of which lies in $[0,s^2/4]$. Hence
\begin{align}\label{eq:fsecond}
 |f''(u)|\leq\frac{s^2}{4}\text{ for }u\in[0,1].
\end{align}

\paragraph{Step 3: Taylor expansion.}
By Taylor's theorem with integral remainder, $f(1)=f(0)+f'(0)+\int_0^1(1-u)f''(u)du$. Since $(a+b)/3=\tau s/3$, combining~\eqref{eq:D-f},~\eqref{eq:fprime} and~\eqref{eq:fsecond} gives
\begin{align*}
 \left|D(a,b)-\frac{a+b}{3}\right|=\tau\cdot\left|\int_0^1(1-u)f''(u)du\right|\leq\frac{\tau s^2}{8}=\frac{(a+b)^2}{8\tau}\leq\frac{(a+b)^2}{4\tau}.
\end{align*}

\paragraph{Step 4: Success probability.}
Since $1-e^{-s}\leq s$,
\begin{align*}
 0\leq1-p_D(a,b)=\frac{1-e^{-s}}{2}\leq\frac{s}{2}=\frac{a+b}{2\tau}.
\end{align*}
This completes the proof.
\end{proof}

\subsection{Proof of \Cref{thm:n2}}\label{app:proof:thm:n2}
\thmNTwo*

\begin{proof}
For $n=2$, Swap-ASAP reduces to a one-dimensional process, the age of the oldest stored link. We find its stationary density by a level-crossing argument, read off the rate, the delivered age and the busy period, and finally prove optimality by an exchange argument.

\paragraph{Step 1: The age of the oldest link.}
An arrival on the empty span has age $0$, so it is swapped immediately with the oldest stored link. Hence at most one span is occupied at any time. While the chain is busy, let $O(t)$ be the age of the oldest stored link. Between events, $O$ increases at unit rate. The oldest link is removed either by a swap, at rate $\lambda$, or by expiration when $O$ reaches $T$. If it is removed at age $u$, let $G$ be the time from its birth to the next arrival on its span. By the memorylessness of the Poisson process, $G\sim\mathrm{Exp}(\lambda)$. If $G<u$, the new oldest link has age $u-G$; otherwise the chain becomes empty.

\paragraph{Step 2: The stationary density is constant.}
Let $h$ be the stationary density of $O$ on $(0,T)$ over both spans, and let $p_0$ be the stationary probability that the chain is empty. Fix $a\in(0,T)$. The level $a$ is upcrossed at rate $h(a)$. It is downcrossed when the oldest link is removed at an age $u>a$ and $G>u-a$, which has probability $e^{-\lambda(u-a)}$. Equating the two rates,
\begin{align}\label{eq:headbalance}
 h(a)=\lambda\int_a^Th(u)e^{-\lambda(u-a)}du+h(T)e^{-\lambda(T-a)}.
\end{align}
Differentiating~\eqref{eq:headbalance} and substituting~\eqref{eq:headbalance} back,
\begin{align*}
 h'(a)=-\lambda h(a)+\lambda\cdot\Bigl[\lambda\int_a^Th(u)e^{-\lambda(u-a)}du+h(T)e^{-\lambda(T-a)}\Bigr]=-\lambda h(a)+\lambda h(a)=0,
\end{align*}
so $h$ is constant. The chain leaves the empty state at rate $2\lambda p_0$, which equals the upcrossing rate $h(0)$ of the level $0$. Together with $p_0+T\cdot h(0)=1$, this gives
\begin{align}\label{eq:p0}
 p_0=\frac{1}{1+2\lambda T}\text{, and }h(a)=\frac{2\lambda}{1+2\lambda T}.
\end{align}

\paragraph{Step 3: Rate, delivered age and busy period.}
While the chain is busy, every arrival on the empty span is delivered, so by~\eqref{eq:p0},
\begin{align*}
 R_2^{\ASAP}=\lambda\cdot(1-p_0)=\frac{2\lambda^2T}{1+2\lambda T}.
\end{align*}
A delivered link has the age of the oldest link at the arrival instant. By the PASTA property, these arrivals sample the density $h/(1-p_0)=1/T$, so the delivered age is uniform on $(0,T)$. Idle periods are exponential with mean $1/(2\lambda)$, so renewal-reward gives, for a busy period $B$,
\begin{align*}
 p_0=\frac{1/(2\lambda)}{1/(2\lambda)+\E B}\text{, and hence by~\eqref{eq:p0}, }\E B=\frac{1-p_0}{2\lambda p_0}=T.
\end{align*}

\paragraph{Step 4: Sample-path optimality.}
Without distillation, a delivery pairs one arrival on each span, and arrivals at times $u$ and $v$ can be paired exactly when $|u-v|<T$. Swap-ASAP matches the earliest pair whose times differ by less than $T$ and then proceeds greedily. We show that crossed pairs can always be uncrossed. Let $u_1\leq u_2$ be arrival times on one span and $v_1\leq v_2$ on the other, and suppose that the crossed pairs $(u_1,v_2)$ and $(u_2,v_1)$ are feasible. If $v_1\geq u_1$, then $|u_1-v_1|\leq v_2-u_1$; otherwise $|u_1-v_1|\leq u_2-v_1$. The same argument applies to $|u_2-v_2|$, so
\begin{align*}
 \max\{|u_1-v_1|,|u_2-v_2|\}\leq\max\{|u_1-v_2|,|u_2-v_1|\}<T,
\end{align*}
and the uncrossed pairs are feasible. Hence any feasible matching can be modified to contain the first Swap-ASAP pair without reducing its size; if only one of the two arrivals is matched, we replace its partner. Removing this pair and repeating the argument shows that no policy without distillation delivers more than Swap-ASAP by any time $t$. Regeneration with finite mean cycle length follows from the occurrence of arrival-free intervals of length $T$. This completes the proof.
\end{proof}

\subsection{Proof of \Cref{thm:strictgain}}\label{app:proof:thm:strictgain}
\thmStrictGain*

\begin{proof}
For the lower bound, we couple Distill-at-Expiry with Swap-ASAP and show that it never shortens a busy period and strictly lengthens it on an explicit event. Since both policies deliver at rate $\lambda$ while busy, a longer busy period means a higher rate. For the upper bounds, we dominate every policy by an M/D/1 workload and count the deliveries that distillation can add in each busy period of the workload.

\paragraph{Step 1: Distill-at-Expiry never shortens a busy period.}
Start both systems with one link of age zero and couple their first busy periods through the same arrivals. Call $T-a$ the remaining lifetime of a link of age $a$, and consider an injection from the Swap-ASAP inventory into the Distill-at-Expiry inventory that maps each link to one with no smaller remaining lifetime. Same-span arrivals, oldest-first swaps and expirations preserve this injection. At a distillation, the expiring input has remaining lifetime $0$, and its partner of age $a>T/2$ is replaced by a link of age $(T+a)/3$, whose remaining lifetime is larger by $(2a-T)/3>0$. Hence the injection is preserved, and Distill-at-Expiry does not become empty before the first busy period of Swap-ASAP ends.

\paragraph{Step 2: An event on which the busy period is longer.}
Fix $s\in(0,T/2)$, and consider the event that the only further arrival on the initial span in $(0,3T/2]$ occurs at time $s$, and that no arrival occurs on the other span in $(0,3T/2]$. Its probability density in $s$ is $\lambda e^{-3\lambda T/2}\cdot e^{-3\lambda T/2}=\lambda e^{-3\lambda T}$. On this event, the busy period of Swap-ASAP ends at $T+s$, when the second link expires. Distill-at-Expiry distills at time $T$, since the second link then has age $T-s>T/2$. The output has age $(2T-s)/3$ and expires at time $T+(T+s)/3$, which exceeds $T+s$ by $(T-2s)/3$. Both times are at most $3T/2$, so no further arrival interferes. These events are disjoint for different $s$, and the busy period of Swap-ASAP has mean $T$ by \Cref{thm:n2}. Together with Step 1,
\begin{align}\label{eq:busy-longer}
 \E[\text{busy period}]\geq T+\int_0^{T/2}\lambda e^{-3\lambda T}\cdot\frac{T-2s}{3}ds=T+\frac{\lambda e^{-3\lambda T}}{3}\cdot\Bigl[Ts-s^2\Bigr]_0^{T/2}=T+\Delta.
\end{align}

\paragraph{Step 3: From busy periods to rates.}
While Distill-at-Expiry is busy, only one span is occupied, since distillation acts on a single span and arrivals on the other span are swapped immediately. So deliveries occur at rate $\lambda$ while the chain is busy, and idle periods are exponential with rate $2\lambda$. Cycles between empty states have finite mean (\Cref{lem:renewal}), so by renewal-reward,
\begin{align}\label{eq:busy-rate}
 R_2^{\mathrm{exp}}=\frac{\lambda\cdot\E[\text{busy period}]}{1/(2\lambda)+\E[\text{busy period}]}.
\end{align}
Let $\phi(B)=2\lambda^2B/(1+2\lambda B)$ be the right-hand side of~\eqref{eq:busy-rate} with mean busy period $B$. Then $\phi'(B)=2\lambda^2/(1+2\lambda B)^2>0$ and $R_2^{\ASAP}=\phi(T)$ by~\eqref{eq:n2}. Hence by~\eqref{eq:busy-longer},
\begin{align*}
 R_2^{\mathrm{exp}}-R_2^{\ASAP}\geq\phi(T+\Delta)-\phi(T)=\frac{2\lambda^2\Delta}{(1+2\lambda T)\bigl(1+2\lambda(T+\Delta)\bigr)}.
\end{align*}
Since $R_2^*\geq R_2^{\mathrm{exp}}$, this proves~\eqref{eq:gainbounds}.

\paragraph{Step 4: The bound for all loads.}
Each delivery uses a distinct arrival on each span, so $N_2^\pi(t)$ is at most the number of arrivals on the first span by time $t$, whose mean is $\lambda t$. Hence $R_2^*\leq\lambda$, and by~\eqref{eq:n2},
\begin{align*}
 R_2^*-R_2^{\ASAP}\leq\lambda-\frac{2\lambda^2T}{1+2\lambda T}=\frac{\lambda}{1+2\lambda T}.
\end{align*}
Dividing by $R_2^{\ASAP}$ gives the relative bound in~\eqref{eq:densebound}.

\paragraph{Step 5: Domination by an M/D/1 workload.}
To prove~\eqref{eq:sparseupper}, we need a busy period that contains all the ancestors of every delivery, under every policy. For the stored links, let
\begin{align}\label{eq:work}
 W(t)=\sum_{\ell}\bigl(2T-a_\ell(t)\bigr).
\end{align}
Each term in~\eqref{eq:work} exceeds $T$, so $W(t)=0$ exactly when the chain is empty. An arrival increases $W$ by $2T$. A swap of links of ages $a$ and $b$ delivers the output and decreases $W$ by $4T-a-b>3T$. A distillation of links of ages $a,b<T$ decreases $W$ by $2T-2(a+b)/3>0$, and expirations decrease $W$ by $T$. Between events, $W'(t)$ equals minus the number of stored links, which is at most $-1$ while the chain is busy.

Let $Q$ be the workload of an M/D/1 queue with arrival rate $2\lambda$ and service time $2T$, driven by the superposed arrivals, so that $Q$ jumps by $2T$ at each arrival and $Q'(t)=-\ind\{Q(t)>0\}$. We claim that $W\leq Q$. Suppose $W(t_0)>Q(t_0)$, and let $t_1=\sup\{t\leq t_0:W(t)\leq Q(t)\}$. On $(t_1,t_0]$ we have $W>Q\geq0$, so $W'\leq-1\leq Q'$ between events, and $W$ jumps by at most the jump of $Q$ at events. Hence $W(t_0)-Q(t_0)\leq W(t_1)-Q(t_1)\leq0$, a contradiction. So the chain is empty whenever $Q$ is zero, under every policy.

Let $N$ be the number of arrivals in a busy period of $Q$, including the first. Each service time contains an independent Poisson$(\mu)$ number of arrivals with $\mu=4\lambda T$, so $N$ is the total progeny of a Galton--Watson process and has the Borel distribution $\Pp(N=j)=e^{-j\mu}(j\mu)^{j-1}/j!$. For $4\lambda T<1$, this gives
\begin{align}
 &\E N=\frac{1}{1-4\lambda T}\text{, and }\E N^2=\frac{1}{(1-4\lambda T)^3},\nonumber\\
 &\Pp(N=1)=e^{-4\lambda T}\text{, }\Pp(N=2)=4\lambda T\cdot e^{-8\lambda T}\text{, and }\Pp(N=3)=24(\lambda T)^2\cdot e^{-12\lambda T}.\label{eq:branching}
\end{align}
A busy period with $N$ arrivals has length $2TN$, and the idle period has mean $1/(2\lambda)$. So by~\eqref{eq:branching}, the mean cycle length is
\begin{align}\label{eq:workcycle}
 \frac{1}{2\lambda}+\frac{2T}{1-4\lambda T}=\frac{1}{2\lambda(1-4\lambda T)}.
\end{align}

\paragraph{Step 6: Counting the deliveries added by distillation.}
Call a delivery marked if a distillation appears among its ancestors. Removing the marked intermediate links and the operations that follow from them leaves a feasible schedule without distillation that retains every unmarked delivery. By the sample-path optimality in \Cref{thm:n2},
\begin{align}\label{eq:marked}
 N_2^\pi(t)-N_2^{\ASAP}(t)\leq\#\{\text{marked deliveries of }\pi\text{ by }t\}.
\end{align}
A marked delivery has at least three distinct elementary ancestors, since its distillation consumes two links on one span and the delivery also needs a link on the other span. Different deliveries have disjoint ancestors, since links are consumed and never copied. Every ancestor of a delivery remains in some stored link from its arrival until the delivery, so by Step 5 all ancestors of a delivery lie in one busy period of $Q$. Hence a busy period with $N$ arrivals contains at most $N\cdot\ind\{N\geq3\}/3$ marked deliveries. By renewal-reward for $Q$, together with~\eqref{eq:marked},~\eqref{eq:branching} and~\eqref{eq:workcycle},
\begin{align*}
 R_2^*-R_2^{\ASAP}&\leq\frac{2\lambda(1-4\lambda T)}{3}\cdot\bigl[\E N-\Pp(N=1)-2\Pp(N=2)\bigr]\\
 &=\frac{2\lambda(1-4\lambda T)}{3}\cdot\left[\frac{1}{1-4\lambda T}-e^{-4\lambda T}-8\lambda Te^{-8\lambda T}\right],
\end{align*}
which is~\eqref{eq:sparseupper}. The policy need not be regenerative, since the busy periods of $Q$ bound its counts on every sample path. The busy period in progress at time $t$ started at some time $t-u$ with $u\geq0$, has length $2TN>u$, and busy periods start at rate at most $2\lambda$. So the number of its arrivals has mean at most $2\lambda\int_0^\infty\E[N\cdot\ind\{2TN>u\}]du=4\lambda T\cdot\E N^2<\infty$, and this boundary term vanishes after division by $t$. This completes the proof.
\end{proof}

\subsection{Proof of \Cref{thm:sparsegain}}\label{app:proof:thm:sparsegain}
\thmSparseGain*

\begin{proof}
We sort the busy periods of the workload $Q$ from the proof of \Cref{thm:strictgain} by their number of arrivals $N$. Busy periods with at most two arrivals admit no gain. Busy periods with exactly three arrivals give the leading-order gain, which we compute exactly and show that Distill-at-Expiry attains. Busy periods with four or more arrivals are rarer by a further factor of $\lambda T$. Throughout, let $x=\lambda T<1/4$; measuring time in units of $1/\lambda$ shows that every rate divided by $\lambda$ depends only on $x$.

\paragraph{Step 1: Which busy periods with three arrivals admit a gain.}
A busy period with at most two arrivals admits no improvement over Swap-ASAP, since a marked delivery needs three arrivals by Step 6 of the proof of \Cref{thm:strictgain}. In a busy period with three arrivals, an additional delivery requires two arrivals on one span and one on the other, while Swap-ASAP delivers nothing. The two arrivals on the same span must come first. Indeed, if the opposite arrival is first, it expires before both potential partners whenever Swap-ASAP delivers nothing, and if it is second, the two same-span arrivals are separated by at least $2T$ and cannot both be stored.

\paragraph{Step 2: The region of arrival times with a gain.}
By symmetry, let the arrivals on one span occur at times $0$ and $s$, and the arrival on the other span at $u>s$. The first two must coexist, so $s<T$, and Swap-ASAP delivers nothing exactly when $u\geq T+s$. A distillation at time $v\in[s,T]$ combines ages $v$ and $v-s$, so its output has age $(2v-s)/3$ and expires at time $T+(v+s)/3$, which is largest at $v=T$. Hence an additional delivery is possible exactly in the region
\begin{align}\label{eq:triangle}
 0<s<T/2\text{, and }T+s<u<(4T+s)/3,
\end{align}
whose area is $\int_0^{T/2}\frac{T-2s}{3}ds=\frac{T^2}{12}$.

\paragraph{Step 3: The gain from three arrivals.}
All three arrivals in~\eqref{eq:triangle} belong to one busy period of $Q$, of length $6T$. Given the first arrival and its span, the density of arrivals at $s$ and $u$, with no other arrival in the busy period, is $\lambda^2e^{-12\lambda T}$. Busy periods start at rate $2\lambda(1-4x)$ by~\eqref{eq:workcycle}. So by~\eqref{eq:triangle}, the largest additional rate from such busy periods is
\begin{align}\label{eq:threerate}
 G_3(x)=2\lambda(1-4x)\cdot\lambda^2e^{-12\lambda T}\cdot\frac{T^2}{12}=\frac{\lambda x^2}{6}\cdot(1-4x)e^{-12x}.
\end{align}
Distill-at-Expiry attains every point of~\eqref{eq:triangle}, since it waits until time $T$ and distills exactly when $s<T/2$. It also loses no delivery of Swap-ASAP in busy periods with at most three arrivals.

\paragraph{Step 4: Busy periods with four or more arrivals are negligible.}
By~\eqref{eq:branching},
\begin{align}\label{eq:E4}
 E_4(x)=\E\bigl[N\cdot\ind\{N\geq4\}\bigr]=\frac{1}{1-4x}-e^{-4x}-8xe^{-8x}-72x^2e^{-12x}.
\end{align}
Expanding each term of~\eqref{eq:E4} to second order, $\frac{1}{1-4x}=1+4x+16x^2+o(x^2)$ and $e^{-4x}+8xe^{-8x}+72x^2e^{-12x}=1+4x+16x^2+o(x^2)$, so $\lim_{x\to0}E_4(x)/x^2=0$. Every policy makes at most $N/2$ deliveries in a busy period, so these busy periods change either rate by at most $G_4(x)=\lambda(1-4x)\cdot E_4(x)$.

\paragraph{Step 5: Combining the cases.}
By Steps 3 and 4,
\begin{align*}
 G_3(x)-G_4(x)\leq R_2^{\mathrm{exp}}-R_2^{\ASAP}\leq R_2^*-R_2^{\ASAP}\leq G_3(x)+G_4(x).
\end{align*}
By~\eqref{eq:threerate}, $\lim_{x\to0}G_3(x)/(\lambda x^2)=1/6$, and by Step 4, $\lim_{x\to0}G_4(x)/(\lambda x^2)=0$, which proves~\eqref{eq:exp-leading}. By~\eqref{eq:n2}, $R_2^{\ASAP}/(\lambda x)=2/(1+2x)\to2$. Hence
\begin{align*}
 \lim_{x\to0}\frac{R_2^*-R_2^{\ASAP}}{R_2^{\ASAP}\cdot x}=\lim_{x\to0}\frac{R_2^*-R_2^{\ASAP}}{\lambda x^2}\cdot\frac{\lambda x}{R_2^{\ASAP}}=\frac16\cdot\frac12=\frac{1}{12}.
\end{align*}
This completes the proof.
\end{proof}

\subsection{Proof of \Cref{thm:split}}\label{app:proof:thm:split}
\thmSplit*

The proof has four steps. We first write the Swap-ASAP rate as a series over clusters of arrivals (\Cref{thm:series}), and show that in the high fidelity regime only clusters with exactly $n$ arrivals matter. We then compute the contribution of these clusters, which satisfies the Catalan recursion. Finally, we locate the final swap and find the delivered age.

\paragraph{Step 1: The rate as a series over clusters.}
Superpose the $n$ elementary arrival processes into a single Poisson process of rate $n\lambda$. A \emph{cluster} is a maximal sequence of consecutive arrivals separated by gaps shorter than $T$; a gap of at least $T$ empties the chain. Cluster starts occur at rate $n\lambda e^{-n\lambda T}$. Given that a cluster contains $m$ arrivals, we write its $r$-th arrival as $((e_r-1,e_r),t_r)$, a link of age zero created on the span $(e_r-1,e_r)$ at time $t_r$, where $0=t_1<t_2<\dots<t_m$. The indices $e_1,\dots,e_m$ are independent and uniform on $\{1,\dots,n\}$, and the gaps $g_r=t_r-t_{r-1}$, for $2\leq r\leq m$, are independent with density $n\lambda e^{-n\lambda g}/(1-e^{-n\lambda T})$ on $(0,T)$.

Let $\mathcal{C}=\{((e_r-1,e_r),t_r):1\leq r\leq m\}$ denote the cluster, and let $N_n(\mathcal{C})$ be the number of links on the span $(0,n)$ that Swap-ASAP delivers when it starts from an empty chain and receives the links of $\mathcal{C}$. Swap-ASAP is deterministic, so $N_n(\mathcal{C})$ is a function of $e_1,\dots,e_m$ and $g_2,\dots,g_m$. Since the indices are independent and uniform, and independent of the gaps, the expected number of deliveries in a cluster with $m$ arrivals is
\begin{align}\label{eq:Akm-explicit}
 A_{n,m}=\E\bigl[N_n(\mathcal{C})\mid|\mathcal{C}|=m\bigr]=\frac{1}{n^m}\sum_{e_1,\dots,e_m=1}^{n}\int_{(0,T)^{m-1}}N_n(\mathcal{C})\cdot\prod_{r=2}^{m}\frac{n\lambda e^{-n\lambda g_r}}{1-e^{-n\lambda T}}dg_2\cdots dg_m.
\end{align}
A delivery requires a link on each span $(i-1,i)$, $1\leq i\leq n$, and different deliveries use different arrivals, so $A_{n,m}=0$ for $m<n$ and $A_{n,m}\leq m/n$.

\begin{lemma}\label{thm:series}
For every $n\geq2$ and $\kappa\geq n$, let $L_n(\kappa)=n\lambda e^{-2n\lambda T}\sum_{m=n}^{\kappa}\bigl(1-e^{-n\lambda T}\bigr)^{m-1}A_{n,m}$. Then $R_n^{\ASAP}=\lim_{\kappa\to\infty}L_n(\kappa)$, and for every $\kappa$,
\begin{align}\label{eq:tail}
 L_n(\kappa)\leq R_n^{\ASAP}\leq L_n(\kappa)+\lambda\bigl(1-e^{-n\lambda T}\bigr)^{\kappa}\cdot\bigl(1+\kappa e^{-n\lambda T}\bigr).
\end{align}
\end{lemma}

\begin{proof}
Clusters do not interact, so renewal-reward over clusters gives the series; the tail bound uses only $A_{n,m}\leq m/n$.

\paragraph{Clusters are independent.}
Each gap is less than $T$ independently with probability $1-e^{-n\lambda T}$, so the number $M$ of arrivals in a cluster satisfies
\begin{align}\label{eq:geomM}
 \Pp(M=m)=e^{-n\lambda T}\bigl(1-e^{-n\lambda T}\bigr)^{m-1}\text{, and }\E M=e^{n\lambda T}.
\end{align}
Under Swap-ASAP, every stored link has age at least the time since its latest elementary ancestor arrived, since a swap produces age $a+b\geq\max\{a,b\}$. Hence all links of a cluster have expired when the next cluster starts, and different clusters do not interact.

\paragraph{Renewal-reward.}
The time between consecutive cluster starts is the sum of $M$ interarrival times, so by Wald's identity its mean is $\E M/(n\lambda)$. By renewal-reward and~\eqref{eq:geomM},
\begin{align*}
 R_n^{\ASAP}=n\lambda e^{-n\lambda T}\cdot\E A_{n,M}=n\lambda e^{-n\lambda T}\sum_{m=n}^\infty e^{-n\lambda T}\bigl(1-e^{-n\lambda T}\bigr)^{m-1}A_{n,m}=\lim_{\kappa\to\infty}L_n(\kappa).
\end{align*}
The partial sums $L_n(\kappa)$ are nondecreasing in $\kappa$, and the limit is finite since $\E A_{n,M}\leq\E M/n<\infty$.

\paragraph{The tail.}
All terms are nonnegative, so $L_n(\kappa)\leq R_n^{\ASAP}$. Let $q=1-e^{-n\lambda T}$. For $0\leq q<1$,
\begin{align}\label{eq:qsum}
 \sum_{m>\kappa}mq^{m-1}=\frac{d}{dq}\frac{q^{\kappa+1}}{1-q}=\frac{(\kappa+1)q^{\kappa}(1-q)+q^{\kappa+1}}{(1-q)^2}=\frac{q^{\kappa}\bigl(1+\kappa(1-q)\bigr)}{(1-q)^2}.
\end{align}
Using $A_{n,m}\leq m/n$, $e^{-2n\lambda T}=(1-q)^2$ and~\eqref{eq:qsum}, the omitted terms are at most
\begin{align*}
 \lambda(1-q)^2\sum_{m>\kappa}mq^{m-1}=\lambda\bigl(1-e^{-n\lambda T}\bigr)^{\kappa}\cdot\bigl(1+\kappa e^{-n\lambda T}\bigr).
\end{align*}
This completes the proof.
\end{proof}

\begin{proof}[Proof of \Cref{thm:split}]
We continue from Step 1.

\paragraph{Step 2: Only clusters with $n$ arrivals matter.}
Let $x=\lambda T$. By~\eqref{eq:tail} with $\kappa=n$, and since $1-e^{-nx}\leq nx$,
\begin{align*}
 0\leq\frac{R_n^{\ASAP}-L_n(n)}{\lambda x^{n-1}}\leq\frac{(1-e^{-nx})^n\cdot(1+ne^{-nx})}{x^{n-1}}\leq n^n(1+n)\cdot x,
\end{align*}
which tends to zero. So only clusters with exactly $n$ arrivals matter in the limit, and such a cluster produces a delivery only if it has exactly one arrival on each span $(i-1,i)$.

\paragraph{Step 3: The Catalan recursion.}
With one arrival on each span, the spans that have received a link form disjoint runs of consecutive spans, and Swap-ASAP collapses each run into a single link. Let $c(t)$ be the number of runs at time $t$. Each run is one link aging at unit rate, and a swap of ages $a$ and $b$ produces age $a+b$. Hence the sum of the ages increases at rate $c(t)$ and is preserved by swaps, and the final age is
\begin{align}\label{eq:ageintegral}
 A=\int c(t)dt.
\end{align}
The sum of the ages is nondecreasing, so if $A<T$, every intermediate age is below $T$ and all the required swaps are eligible.

Let $V_n(a)$ be the volume of the set of arrival times in $(-\infty,0]^n$, one on each span, whose collapsed link has age at most $a$ at time zero. Set $V_0\equiv1$, so that $dV_0$ is a unit mass at zero. We claim that $V_n(a)=C_na^n/n!$. Condition on the last arrival, on the span $(j-1,j)$ at time $-u$. The runs to its left and right then have ages $y$ and $z$, distributed according to $dV_{j-1}$ and $dV_{n-j}$, and the age at time zero is $y+z+u$ by~\eqref{eq:ageintegral}. For $p+q=n-1$, the induction hypothesis and the Beta integral give $\int_{y+z\leq w}dV_p(y)dV_q(z)=C_pC_q\cdot w^{n-1}/(n-1)!$. Hence, by the Catalan recursion $\sum_{j=1}^nC_{j-1}C_{n-j}=C_n$,
\begin{align}\label{eq:volume}
 V_n(a)=\sum_{j=1}^nC_{j-1}C_{n-j}\int_0^a\frac{(a-u)^{n-1}}{(n-1)!}du=C_n\cdot\frac{a^n}{n!}.
\end{align}

\paragraph{Step 4: The leading-order rate.}
Fixing the last arrival at time zero instead, the accepted volume of the earlier arrival times is $\sum_jC_{j-1}C_{n-j}\cdot T^{n-1}/(n-1)!=C_nT^{n-1}/(n-1)!$. A cluster with $n$ arrivals produces a delivery exactly when its indices are distinct and its arrival times are accepted. Each ordering of the indices has probability $n^{-n}$, and every accepted configuration has all gaps below $T$. So if the gaps were uniform on $(0,T)$, we would have $A_{n,n}=C_n/(n^n(n-1)!)$. The gap density $n\lambda e^{-n\lambda g}/(1-e^{-nx})$ differs from $1/T$ by a factor between $nxe^{-nx}/(1-e^{-nx})$ and $nx/(1-e^{-nx})$, and both tend to one. Hence $A_{n,n}\to C_n/(n^n(n-1)!)$, and since $(1-e^{-nx})/x\to n$,
\begin{align*}
 \lim_{x\to0}\frac{L_n(n)}{\lambda x^{n-1}}=\lim_{x\to0}ne^{-2nx}\cdot\Bigl(\frac{1-e^{-nx}}{x}\Bigr)^{n-1}\cdot A_{n,n}=n\cdot n^{n-1}\cdot\frac{C_n}{n^n(n-1)!}=\frac{C_n}{(n-1)!}.
\end{align*}
By Step 2, this proves~\eqref{eq:catalan-rate}.

\paragraph{Step 5: The location of the final swap.}
By~\eqref{eq:volume}, under the limiting law the span $J$ of the last arrival satisfies
\begin{align}\label{eq:lastsegment}
 \Pp(J=j)=\frac{C_{j-1}C_{n-j}}{C_n}.
\end{align}
For $1<j<n$, the joint density of $(y,z)$ is proportional to $y^{j-2}z^{n-j-1}$. With $w=y+z$ and $\zeta=y/(y+z)$, we have $y^{j-2}z^{n-j-1}dydz=w^{n-2}\zeta^{j-2}(1-\zeta)^{n-j-1}dwd\zeta$, so $w$ and $\zeta$ are independent and $\zeta\sim\mathrm{Beta}(j-1,n-j)$. The new link is first swapped with the older run, so the final swap is at node
\begin{align*}
 i=\begin{cases}1,&J=1,\\n-1,&J=n,\\J,&1<J<n\text{ and }y\geq z,\\J-1,&1<J<n\text{ and }y<z.\end{cases}
\end{align*}
The final swap is at node $1$ if $J=1$, or if $J=2$ and $\zeta<1/2$ with $\zeta\sim\mathrm{Beta}(1,n-2)$. Since $\Pp(\mathrm{Beta}(1,n-2)<\tfrac12)=1-2^{-(n-2)}$, by~\eqref{eq:lastsegment},
\begin{align*}
 \Pp(i=1)=\frac{C_{n-1}+C_{n-2}\bigl(1-2^{-(n-2)}\bigr)}{C_n}.
\end{align*}
By symmetry, $\Pp(i=n-1)=\Pp(i=1)$, which proves~\eqref{eq:ends}. Since $C_n=C_{n-1}\cdot2(2n-1)/(n+1)$,
\begin{align*}
 \frac{C_{n-1}}{C_n}=\frac{n+1}{2(2n-1)}\to\frac14\text{, and }\frac{C_{n-2}}{C_n}=\frac{n(n+1)}{4(2n-1)(2n-3)}\to\frac1{16},
\end{align*}
so the elementary fraction tends to $2(1/4+1/16)=5/8$.

For $n=2m$, the final swap is at node $m$ if $J=m$ and $\zeta\geq1/2$, or if $J=m+1$ and $\zeta<1/2$, and the two cases have equal probability by symmetry. Since $\Pp(\mathrm{Beta}(m-1,m)>\tfrac12)=\Pp(\mathrm{Bin}(2m-2,\tfrac12)\leq m-2)=\frac12\bigl(1-4^{-(m-1)}\binom{2m-2}{m-1}\bigr)$, by~\eqref{eq:lastsegment},
\begin{align}\label{eq:middle}
 \lim_{\lambda T\to0}\frac{R_{2m}^m}{R_{2m}^{\ASAP}}=\Pp(i=m)=\frac{C_{m-1}C_m}{C_{2m}}\cdot\left(1-\frac{1}{4^{m-1}}\binom{2m-2}{m-1}\right).
\end{align}
The second factor in~\eqref{eq:middle} tends to one, and since $C_n\sqrt{\pi}n^{3/2}/4^n$ tends to one,
\begin{align*}
 \lim_{m\to\infty}(2m)^{3/2}\cdot\frac{C_{m-1}C_m}{C_{2m}}=\lim_{m\to\infty}(2m)^{3/2}\cdot\frac{4^{2m-1}}{\pi m^3}\cdot\frac{\sqrt{\pi}(2m)^{3/2}}{4^{2m}}=\frac{2}{\sqrt{\pi}}.
\end{align*}
So the balanced fraction~\eqref{eq:middle} decays as $2/(\sqrt{\pi}n^{3/2})$ and tends to zero.

\paragraph{Step 6: The delivered age.}
Conditioning on the final swap location restricts only $\zeta$, so the total age $w$ retains a density proportional to $w^{n-2}$ on $(0,T)$. Hence
\begin{align*}
 \Pp(A\leq a\mid i)=\frac{\int_0^aw^{n-2}dw}{\int_0^Tw^{n-2}dw}=\left(\frac{a}{T}\right)^{n-1}.
\end{align*}
The cases $J=1$ and $J=n$ follow in the same way from $dV_{n-1}$, whose density is proportional to $w^{n-2}$ by~\eqref{eq:volume}. This proves~\eqref{eq:age-law} and completes the proof.
\end{proof}

\subsection{Proof of \Cref{thm:pairtiming}}\label{app:proof:thm:pairtiming}
\thmPairTiming*

\begin{proof}
On the long side, we first show that distillation cannot help when the $(0,1)$ link fits a long link. Otherwise, every policy reduces to a planned distillation time, used if no arrival has come by then, and we optimize this time for each of the two plans. On the short side, every useful distillation succeeds, so distilling at once is optimal. Let $E_1,E_2$ be the first two interarrival times of new $(0,1)$ links after a given time.

\paragraph{Step 1: The baseline of retaining both long links.}
Suppose that both long links are retained from time $v\leq T-b$. The first arrival yields a swap if it comes before the younger link expires, and it is matched with the older link if it comes before the older link expires. A second swap therefore requires two arrivals before the older and younger links expire, respectively. Hence the expected number of swaps is
\begin{align}
 K_v&=\Pp(E_1\leq T-a-v)+\Pp(E_1\leq T-b-v,E_1+E_2\leq T-a-v)\nonumber\\
 &=2-e^{-\lambda(T-b-v)}-\bigl(1+\lambda(T-b-v)\bigr)e^{-\lambda(T-a-v)}.\label{eq:retain}
\end{align}

\paragraph{Step 2: Long side, when the $(0,1)$ link fits a long link.}
Let $a+s<T$. Each long link takes part in at most one swap, the $(0,1)$ link in at most one, and a distillation leaves at most one long link. Hence two swaps require both long links to be swapped without distillation, one of them with a new arrival. If $b+s<T$, this needs a new arrival before the younger long link expires, so the expected number of swaps is at most $1+\Pp(E_1\leq T-a)=2-e^{-\lambda(T-a)}$, which \Cref{alg:longside} attains. If $a+s<T\leq b+s$, the older long link can never be swapped with the $(0,1)$ link, since at time $t$ their ages sum to $b+s+2t\geq T$. So two swaps require a new arrival before the older link expires, and the bound $2-e^{-\lambda(T-b)}$ is attained. In both cases distillation cannot help, which gives the indicator in~\eqref{eq:longside-gains}.

\paragraph{Step 3: Long side, reduction to a planned distillation time.}
Let $a+s\geq T$. At time $t$, a long link and the $(0,1)$ link have ages summing to at least $a+s+2t\geq T$, so the $(0,1)$ link can only be used by a distillate. If an arrival occurs while both long links are stored, matching the older link gives one swap and leaves the younger link, which weakly dominates every other action. Afterwards one long link remains, and it can neither be distilled nor swapped with the $(0,1)$ link. Before the first arrival only the elapsed time matters, so a policy is a planned time $v\leq T-b$ together with an action at $v$ if no arrival has occurred. Before $v$ every plan coincides with retention, and no arrival occurs before $v$ with probability $e^{-\lambda v}$. Hence, by~\eqref{eq:retain}, a plan improves on retention by
\begin{align}\label{eq:plangain}
 e^{-\lambda v}\cdot\bigl(R(v)-K_v\bigr),
\end{align}
where $R(v)$ is the expected number of swaps after the action at $v$.

\paragraph{Step 4: Distilling for the $(0,1)$ link.}
Distilling at time $v$ produces a link of age $(a+b+2v)/3$, which can be swapped with the $(0,1)$ link, now of age $s+v$, exactly when $v<(3T-3s-a-b)/5$. Then $R(v)=1$, and by~\eqref{eq:retain} and~\eqref{eq:plangain},
\begin{align*}
 e^{-\lambda v}\cdot(1-K_v)=e^{-\lambda(T-b)}-e^{-\lambda v}+\bigl(1+\lambda(T-b-v)\bigr)e^{-\lambda(T-a)}.
\end{align*}
Its derivative in $v$ is $\lambda(e^{-\lambda v}-e^{-\lambda(T-a)})\geq0$, since $v\leq T-b\leq T-a$. So the supremum is attained as $v\uparrow\tau_e$, which gives $\Delta_e$ in~\eqref{eq:delta-e}.

\paragraph{Step 5: Distilling at expiry.}
If the distillate is kept for new arrivals, it expires at time $T-(a+b)/3+v/3$, so $R(v)=1-e^{-\lambda(T-(a+b+2v)/3)}$, and by~\eqref{eq:retain} and~\eqref{eq:plangain},
\begin{align*}
 e^{-\lambda v}\cdot\bigl(R(v)-K_v\bigr)=-e^{-\lambda v}-e^{-\lambda(T-(a+b)/3+v/3)}+e^{-\lambda(T-b)}+\bigl(1+\lambda(T-b-v)\bigr)e^{-\lambda(T-a)}.
\end{align*}
Its derivative is $\lambda(e^{-\lambda v}-e^{-\lambda(T-a)}+\frac13e^{-\lambda(T-(a+b)/3+v/3)})>0$, so the maximum is at $v=T-b$. There, $T-(a+b)/3+(T-b)/3=(T-a)+(T-2b+2a)/3$, and the improvement is
\begin{align*}
 e^{-\lambda(T-a)}-e^{-\lambda(T-a)}\cdot e^{-\lambda(T-2b+2a)/3}=\Delta_f,
\end{align*}
which is positive exactly when $b-a<T/2$. Without distillation the $(0,1)$ link cannot be used, so retention is the best policy without distillation. Hence, by Steps 4 and 5, the improvement is $\max\{0,\Delta_e,\Delta_f\}$, which \Cref{alg:longside} attains. This proves~\eqref{eq:longside-gains}.

\paragraph{Step 6: The short side.}
A new $(0,1)$ link has age $0$, so it extends the long link exactly when it arrives before the long link expires, which happens with probability $1-e^{-\lambda(T-s)}$. If $a<T-s$, swapping immediately succeeds with probability one. If $a\geq T-s$, a stored link has age at least $a+u\geq T-s-u$ at time $u$, so without distillation the best success probability is $1-e^{-\lambda(T-s)}$. Distilling at time $u$ produces age $(a+b+2u)/3$, which is less than $T-s-u$ exactly when $u<(3T-3s-a-b)/5$. This interval is nonempty exactly when $a+b<3(T-s)$. In that case \Cref{alg:elemside} succeeds with probability one, since it distills at $u=0$ and the distillate, of age $(a+b)/3<T-s$, can be swapped. Otherwise no distillation at any time produces a link that can be swapped. Subtracting $1-e^{-\lambda(T-s)}$ gives~\eqref{eq:longgain}. This completes the proof.
\end{proof}

\subsection{Proof of \Cref{thm:pairregimes}}\label{app:proof:thm:pairregimes}
\corPairRegimes*

\begin{proof}
By \Cref{thm:pairtiming}, the optimal policy uses the plan with the largest of $\Delta_e$, $\Delta_f$ and $0$. The first two items compare these directly. For the third, we scale both $\Delta_e$ and $\Delta_e-\Delta_f$ by $e^{\lambda\tau_e}$ and show that each crosses zero exactly once as $\lambda$ grows.

\paragraph{Step 1: Items 1 and 2.}
For item 1, $\Delta_e$ is unavailable, and $\Delta_f>0$ exactly when $b-a<T/2$. For item 2, $4b\geq2T+a+3s$ is equivalent to $(3T-3s-a-b)/5\geq T-b$, so $\tau_e=T-b$ and $\Delta_e=e^{-\lambda(T-a)}$ by~\eqref{eq:delta-e}. Since $\Delta_f\leq e^{-\lambda(T-a)}$ by~\eqref{eq:delta-f}, distilling for the $(0,1)$ link is optimal at every $\lambda$.

\paragraph{Step 2: Item 3 has a single threshold.}
Now $\tau_e<T-b$. Multiplying~\eqref{eq:delta-e} and~\eqref{eq:delta-f} by $e^{\lambda\tau_e}$, and using $(T-a)+(T-2b+2a)/3=(4T-a-2b)/3$,
\begin{align}
 k(\lambda)&=e^{\lambda\tau_e}\Delta_e=e^{-\lambda(T-b-\tau_e)}-1+\bigl(1+\lambda(T-b-\tau_e)\bigr)e^{-\lambda(T-a-\tau_e)},\label{eq:kfun}\\
 h(\lambda)&=e^{\lambda\tau_e}(\Delta_e-\Delta_f)=e^{-\lambda(T-b-\tau_e)}-1+\lambda(T-b-\tau_e)e^{-\lambda(T-a-\tau_e)}+e^{-\lambda((4T-a-2b)/3-\tau_e)}.\label{eq:hfun}
\end{align}
Both equal $1$ at $\lambda=0$ and tend to $-1$ as $\lambda\to\infty$. Differentiating~\eqref{eq:kfun},
\begin{align*}
 k'(\lambda)=(T-b-\tau_e)\cdot\bigl[e^{-\lambda(T-a-\tau_e)}-e^{-\lambda(T-b-\tau_e)}\bigr]-(T-a-\tau_e)\cdot\bigl(1+\lambda(T-b-\tau_e)\bigr)e^{-\lambda(T-a-\tau_e)},
\end{align*}
which is negative since $b\geq a$. The same comparison applied to~\eqref{eq:hfun} shows that $h'(\lambda)<0$. Hence $k$ and $h$ each have a unique root. Let $\lambda_e$ be the root of $h$ if $b-a<T/2$, and the root of $k$ otherwise. Then $\Delta_e$ exceeds $\max\{0,\Delta_f\}$ exactly when $\lambda<\lambda_e$, and for $\lambda>\lambda_e$ the optimal plan is the better of distilling at $T-b$ and retaining both links, as in item 1.

\paragraph{Step 3: Bounds on the threshold.}
We show that
\begin{align}\label{eq:lambda-e}
 \frac{\log2}{\max\{T-a,(4T-a-2b)/3\}-\tau_e}\leq\lambda_e\leq\frac{2}{T-b-\tau_e}.
\end{align}
Let $M=\max\{T-a,(4T-a-2b)/3\}$. Since $T-b\leq T-a\leq M$, by~\eqref{eq:kfun} and~\eqref{eq:hfun} both $k(\lambda)$ and $h(\lambda)$ are at least $2e^{-\lambda(M-\tau_e)}-1$, which is positive when $\lambda(M-\tau_e)<\log2$. This gives the lower bound. Conversely, since $T-a\geq T-b$, writing $u=\lambda(T-b-\tau_e)$ in~\eqref{eq:kfun} gives
\begin{align*}
 k(\lambda)\leq(2+u)e^{-u}-1,
\end{align*}
which is decreasing in $u$ and negative at $u=2$, since $4e^{-2}<1$. So $k(\lambda)<0$ for $\lambda\geq2/(T-b-\tau_e)$, and since $h\leq k$ when $\Delta_f\geq0$, the same holds for $h$. This gives the upper bound and completes the proof.
\end{proof}

\subsection{Proof of \Cref{thm:physical}}\label{app:proof:thm:physical}
\thmPhysical*

\begin{proof}
On the long side, we write the improvement of distilling at expiry as a function of $\lambda$ that vanishes at $\lambda=0$ and whose derivative changes sign at most once. On the short side, a failed distillation can be followed by waiting, so the only cost of delay is a lower success probability.

\paragraph{Step 1: Long side, the improvement as a function of $\lambda$.}
If a new arrival occurs before the older long link expires, both plans swap it with the older link, and the single remaining long link can no longer be distilled. So the plans differ only when there is no arrival before time $T-b$, which has probability $e^{-\lambda(T-b)}$. In that case, retaining the younger link gives a swap with probability $1-e^{-\lambda(b-a)}$ by~\eqref{eq:retain}. Write $p=p_D(T,T-b+a)$ and $d=D(T,T-b+a)$. Distilling at time $T-b$ combines links of ages $T$ and $T-b+a$. It succeeds with probability $p$, and its output is then swapped with probability $1-e^{-\lambda(T-d)}$ if $d<T$, and with probability zero otherwise. If $d\geq T$, distilling never helps and the condition fails, so let $d<T$. The improvement is then $e^{-\lambda(T-b)}\cdot h(\lambda)$, where
\begin{align}\label{eq:hphys}
 h(\lambda)=e^{-\lambda(b-a)}-p\cdot e^{-\lambda(T-d)}-(1-p).
\end{align}

\paragraph{Step 2: Long side, a single sign change.}
By~\eqref{eq:hphys}, $h(0)=0$, and
\begin{align*}
 h'(\lambda)=e^{-\lambda(b-a)}\cdot\Bigl[p\cdot(T-d)\cdot e^{-\lambda(T-d-b+a)}-(b-a)\Bigr]
\end{align*}
changes sign at most once, since the bracket is monotone in $\lambda$. If $p\cdot(T-d)>b-a$, then $h'(0)>0$. In this case $h$ increases and then possibly decreases, so it is positive exactly below its first positive root $\lambda_c$, with $\lambda_c=\infty$ if there is none. If $a<b$, then $h(\lambda)\to-(1-p)<0$, since $p<1$, so $\lambda_c<\infty$. Otherwise $h'(0)\leq0$, and since $h'$ changes sign at most once and $h(\lambda)\to-(1-p)\leq0$, we have $h(\lambda)<0$ for every $\lambda>0$. Hence $\lambda_c=0$.

\paragraph{Step 3: The short side.}
Since $a\geq T-s$, the stored links cannot be swapped with the long link, so without distillation the success probability is $1-e^{-\lambda(T-s)}$. The Werner parameter $W_{distill}$ in Appendix~\ref{app:distillation} increases in each input, so $D(a+u,b+u)$ is nondecreasing in $u$. Hence $D(a+u,b+u)+u$ increases in $u$, and a distillation at time $u$ produces a link that can be swapped only if $u$ is small enough. Suppose that we distill at such a time $u$ if no new link has arrived, and that if the distillation fails, we wait for a new arrival before the long link expires. The success probability is
\begin{align*}
 &\bigl(1-e^{-\lambda u}\bigr)+e^{-\lambda u}\cdot\Bigl[p_D(a+u,b+u)+\bigl(1-p_D(a+u,b+u)\bigr)\bigl(1-e^{-\lambda(T-s-u)}\bigr)\Bigr]\\
 &=1-\bigl(1-p_D(a+u,b+u)\bigr)e^{-\lambda(T-s)}.
\end{align*}
Since $p_D(a+u,b+u)=(1+e^{-(a+b+2u)/\tau})/2$ strictly decreases in $u$, this is maximized only at $u=0$. Subtracting $1-e^{-\lambda(T-s)}$ gives the improvement $p_D(a,b)\cdot e^{-\lambda(T-s)}$. This completes the proof.
\end{proof}

\section{Finite Mean Cycles of Distill-at-Expiry}\label{app:renewal}
\begin{lemma}\label{lem:renewal}
For $n=2$ and every $\lambda,T>0$, the cycles of Distill-at-Expiry between consecutive entrances to the empty state have finite mean.
\end{lemma}

\begin{proof}
Entrances to the empty state are regeneration times, so it suffices to show that they occur at a positive long-run rate. We bound the number of stored links by a stationary quantity, show that the chain empties within a bounded time once arrivals stop, and then use ergodicity to find infinitely many disjoint quiet windows.

\paragraph{Step 1: Reduction to a positive rate of entrances.}
Distill-at-Expiry is deterministic, and after an entrance to the empty state the arrivals form a Poisson process independent of the past. So these entrances are regeneration times. Let $N(t)$ be the number of entrances by time $t$. By the renewal theorem, $N(t)/t$ tends almost surely to the inverse of the mean cycle length, which is zero if the mean is infinite. Hence it suffices to show that $\liminf_{t\to\infty}N(t)/t>0$ almost surely.

\paragraph{Step 2: The number of stored links.}
Let $m(t)$ be the number of stored links. A link is removed by the time its age reaches $T$, so it is stored for at most time $T$. Hence every link stored at time $t$ was created in $(t-T,t]$, either by an arrival or by a distillation. Let $A_j$ and $D_j$ be the numbers of arrivals, on both spans, and of distillations in $(t-jT,t]$. A distillation consumes two links that are stored at that time, and distinct distillations consume distinct links. So the distillations in $(t-jT,t]$ consume $2D_j$ links created in $(t-(j+1)T,t]$, which gives $D_j\leq(A_{j+1}+D_{j+1})/2$. Iterating, and since every $D_j$ is at most the number of arrivals by time $t$,
\begin{align}\label{eq:stored-bound}
 m(t)\leq A_1+D_1\leq A_1+\sum_{j\geq1}2^{-j}A_{j+1}.
\end{align}
Let $X(t)$ be the right-hand side of~\eqref{eq:stored-bound} computed from a stationary Poisson process of rate $2\lambda$ on the whole line that agrees with the arrivals after time $0$. Adding arrivals before time $0$ only increases the right-hand side, so $m(t)\leq X(t)$, and
\begin{align}\label{eq:EX}
 \E X(t)=2\lambda T\cdot\Bigl(1+\sum_{j\geq1}(j+1)2^{-j}\Bigr)=8\lambda T.
\end{align}

\paragraph{Step 3: Without arrivals, the chain empties quickly.}
Suppose that $m(t)\geq1$ and there is no arrival in $(t,t+u]$. Only one span is occupied, so no swaps occur, and new links are created only by distillation. Give the links stored at time $t$ generation zero, and give a distillate one plus the larger generation of its inputs. Since distinct inputs have distinct ancestors, a link of generation $g$ has at least $g+1$ ancestors among the links stored at time $t$, so $g\leq m(t)-1$. Links of generation zero are removed by time $t+T$. A distillate is created while both of its inputs are stored, and its age $(T+a)/3$ exceeds $T/2$ since its partner has age $a>T/2$, so it is removed within time $T/2$ of its creation. By induction, links of generation $g$ are removed by time $t+T+gT/2$. Hence
\begin{align}\label{eq:empty-time}
 \text{the chain is empty at time }t+T\cdot\bigl(1+m(t)/2\bigr).
\end{align}

\paragraph{Step 4: Infinitely many quiet windows.}
Let $M=\max\{1,16\lambda T\}$, so that $\Pp(X(0)\leq M)\geq1/2$ by Markov's inequality and~\eqref{eq:EX}, and let $L=T(1+M/2)$. For $k\geq0$, let $H_k$ be the event that $X(2kL)\leq M$, that there is no arrival in $(2kL,(2k+1)L]$, and that there is an arrival in $((2k+1)L,(2k+2)L]$. On $H_k$, the chain is empty at time $(2k+1)L$ by~\eqref{eq:empty-time}, and this idle period ends before time $(2k+2)L$. So distinct events $H_k$ correspond to distinct idle periods, and
\begin{align*}
 N\bigl((2K+2)L\bigr)\geq\sum_{k=0}^{K}\ind\{H_k\}-1.
\end{align*}
The event $H_k$ is the image of $H_0$ under the shift of the stationary Poisson process by $2kL$, and these shifts are ergodic. Since $X(0)$ depends only on the arrivals before time $0$,
\begin{align*}
 \lim_{K\to\infty}\frac{1}{K}\sum_{k=0}^{K}\ind\{H_k\}=\Pp(H_0)\geq\frac{1}{2}e^{-2\lambda L}\bigl(1-e^{-2\lambda L}\bigr)>0
\end{align*}
almost surely. Hence $\liminf_{t\to\infty}N(t)/t\geq\Pp(H_0)/(2L)>0$, and the mean cycle length is at most $2L/\Pp(H_0)$. This completes the proof.
\end{proof}

The same argument applies to Distill-at-Expiry and to Span-Aware-Distillation (\Cref{sec:ablation}) on a chain of any length $n$, with $2\lambda$ replaced by $n\lambda$ and $M=\max\{1,8n\lambda T\}$. Both policies are deterministic functions of the stored links, every link is removed within time $T$ of its creation, and every swap or distillation consumes two stored links and creates one. Hence~\eqref{eq:stored-bound} holds with $D_j$ the number of swaps and distillations in $(t-jT,t]$. Without arrivals, the number of stored links decreases with every operation, and a link can only be created while its inputs are stored, so the chain is empty by time $t+T\cdot m(t)$. The rest of the proof is unchanged with $L=T(1+M)$. So the cycles have finite mean, and by renewal-reward the limit in~\eqref{eq:objective} exists for both policies.

\bibliographystyle{abbrvnat}
\bibliography{references}

@article{Kimble2008,
  author  = {H. J. Kimble},
  title   = {The Quantum Internet},
  journal = {Nature},
  volume  = {453},
  pages   = {1023--1030},
  year    = {2008},
  doi     = {10.1038/nature07127}
}

@article{Gisin2007,
  author  = {N. Gisin and R. Thew},
  title   = {Quantum Communication},
  journal = {Nature Photonics},
  volume  = {1},
  pages   = {165--171},
  year    = {2007},
  doi     = {10.1038/nphoton.2007.22}
}

@article{Wehner2018,
  author  = {S. Wehner and D. Elkouss and R. Hanson},
  title   = {Quantum Internet: A Vision for the Road Ahead},
  journal = {Science},
  volume  = {362},
  pages   = {eaam9288},
  year    = {2018},
  doi     = {10.1126/science.aam9288}
}

@article{Bennett2014,
  author  = {C. H. Bennett and G. Brassard},
  title   = {Quantum Cryptography: Public Key Distribution and Coin Tossing},
  journal = {Theoretical Computer Science},
  volume  = {560},
  pages   = {7--11},
  year    = {2014},
  doi     = {10.1016/j.tcs.2014.05.025}
}

@article{Pirker2018,
  author  = {A. Pirker and J. Walln{\"o}fer and W. D{\"u}r},
  title   = {Modular Architectures for Quantum Networks},
  journal = {New Journal of Physics},
  volume  = {20},
  number  = {5},
  pages   = {053054},
  year    = {2018},
  doi     = {10.1088/1367-2630/aac2aa}
}

@article{Zukowski1993,
  author  = {M. {\.Z}ukowski and A. Zeilinger and M. A. Horne and A. K. Ekert},
  title   = {{``Event-Ready-Detectors''} {B}ell Experiment via Entanglement Swapping},
  journal = {Physical Review Letters},
  volume  = {71},
  pages   = {4287--4290},
  year    = {1993},
  doi     = {10.1103/PhysRevLett.71.4287}
}

@misc{Schoute2016,
  author  = {E. Schoute and L. Mancinska and T. Islam and I. Kerenidis and S. Wehner},
  title   = {Shortcuts to Quantum Network Routing},
  howpublished = {arXiv:1610.05238},
  year    = {2016}
}

@misc{Chakraborty2019,
  author  = {K. Chakraborty and F. Rozpedek and A. Dahlberg and S. Wehner},
  title   = {Distributed Routing in a Quantum Internet},
  howpublished = {arXiv:1907.11630},
  year    = {2019}
}

@article{Inesta2023,
  author  = {{\'A}. G. I{\~n}esta and G. Vardoyan and L. Scavuzzo and S. Wehner},
  title   = {Optimal Entanglement Distribution Policies in Homogeneous Repeater Chains with Cutoffs},
  journal = {npj Quantum Information},
  volume  = {9},
  pages   = {46},
  year    = {2023}
}

@article{Shchukin2022,
  author  = {E. Shchukin and P. van Loock},
  title   = {Optimal Entanglement Swapping in Quantum Repeaters},
  journal = {Physical Review Letters},
  volume  = {128},
  pages   = {150502},
  year    = {2022}
}

@article{DaiPengWin2020,
  author  = {W. Dai and T. Peng and M. Z. Win},
  title   = {Optimal Remote Entanglement Distribution},
  journal = {IEEE Journal on Selected Areas in Communications},
  volume  = {38},
  number  = {3},
  pages   = {540--556},
  year    = {2020}
}

@misc{Koutsopoulos2024,
  author  = {I. Koutsopoulos},
  title   = {Optimal Fidelity-Aware Entanglement Distribution in Linear Quantum Networks},
  howpublished = {arXiv:2407.09171},
  year    = {2024}
}

@misc{Chander2026,
  author  = {S. Chander and X. Chen and A. Zang},
  title   = {Entanglement Distillation and Swapping Scheduling in Quantum Repeaters with Noisy Memories},
  howpublished = {arXiv:2607.24557},
  year    = {2026}
}

@article{Coopmans2022,
  author  = {T. Coopmans and S. Brand and D. Elkouss},
  title   = {Improved Analytical Bounds on Delivery Times of Long-Distance Entanglement},
  journal = {Physical Review A},
  volume  = {105},
  pages   = {012608},
  year    = {2022}
}

@misc{DaiTowsley2021,
  author  = {W. Dai and D. Towsley},
  title   = {Entanglement Swapping for Repeater Chains with Finite Memory Sizes},
  howpublished = {arXiv:2111.10994},
  year    = {2021}
}

@article{LiCoopmans2025,
  author  = {J. Li and T. Coopmans and P. Emonts and K. Goodenough and J. Tura},
  title   = {Optimising Entanglement Distribution Policies under Classical Communication Constraints Assisted by Reinforcement Learning},
  journal = {Machine Learning: Science and Technology},
  volume  = {6},
  pages   = {035024},
  year    = {2025}
}

@misc{Zubeldia2023,
  author  = {M. Zubeldia and P. R. Jhunjhunwala and S. T. Maguluri},
  title   = {Matching Queues with Abandonments in Quantum Switches: Stability and Throughput Analysis},
  howpublished = {arXiv:2209.12324},
  year    = {2023}
}

@misc{Bhambay2025,
  author  = {S. Bhambay and T. Vasantam and N. Walton},
  title   = {Optimal Scheduling in a Quantum Switch},
  howpublished = {arXiv:2501.05380},
  year    = {2025}
}

@article{Goodenough2025,
  author  = {K. Goodenough and T. Coopmans and D. Towsley},
  title   = {On Noise in Swap {ASAP} Repeater Chains: Exact Analytics, Distributions and Tight Approximations},
  journal = {Quantum},
  volume  = {9},
  pages   = {1744},
  year    = {2025},
  doi     = {10.22331/q-2025-05-15-1744}
}

@article{Bennett1996,
  author  = {C. H. Bennett and G. Brassard and S. Popescu and B. Schumacher and J. A. Smolin and W. K. Wootters},
  title   = {Purification of Noisy Entanglement and Faithful Teleportation via Noisy Channels},
  journal = {Physical Review Letters},
  volume  = {76},
  pages   = {722--725},
  year    = {1996}
}

@article{Pant2017,
  author  = {M. Pant and H. Krovi and D. Towsley and L. Tassiulas and L. Jiang and P. Basu and D. Englund and S. Guha},
  title   = {Routing Entanglement in the Quantum Internet},
  journal = {npj Quantum Information},
  volume  = {5},
  pages   = {25},
  year    = {2019}
}

@article{Briegel1998,
  author  = {H.-J. Briegel and W. D{\"u}r and J. I. Cirac and P. Zoller},
  title   = {Quantum Repeaters: The Role of Imperfect Local Operations in Quantum Communication},
  journal = {Physical Review Letters},
  volume  = {81},
  pages   = {5932--5935},
  year    = {1998}
}

@article{Dur1999,
  author  = {W. D{\"u}r and H.-J. Briegel and J. I. Cirac and P. Zoller},
  title   = {Quantum Repeaters Based on Entanglement Purification},
  journal = {Physical Review A},
  volume  = {59},
  pages   = {169--181},
  year    = {1999}
}

@article{Dur2007,
  author  = {W. D{\"u}r and H.-J. Briegel},
  title   = {Entanglement Purification and Quantum Error Correction},
  journal = {Reports on Progress in Physics},
  volume  = {70},
  pages   = {1381--1424},
  year    = {2007}
}

@book{Stanley2015,
  author    = {Richard P. Stanley},
  title     = {Catalan Numbers},
  publisher = {Cambridge University Press},
  address   = {New York, NY},
  year      = {2015}
}

@article{ShorPreskill2000,
   author  = {Shor, Peter W. and Preskill, John},
   title   = {Simple Proof of Security of the {BB84} Quantum Key Distribution Protocol},
   journal = {Physical Review Letters},
   volume  = {85},
   pages   = {441--444},
   year    = {2000}
 }

@article{Pompili2021,
   author  = {Pompili, M. and Hermans, S. L. N. and Baier, S. and Beukers, H. K. C. and Humphreys, P. C. and Schouten, R. N. and Vermeulen, R. F. L. and Tiggelman, M. J. and dos Santos Martins, L. and Dirkse, B. and Wehner, S. and Hanson, R.},
   title   = {Realization of a Multinode Quantum Network of Remote Solid-State Qubits},
   journal = {Science},
   volume  = {372},
   number  = {6539},
   pages   = {259--264},
   year    = {2021}
 }

@article{Knaut2024,
   author  = {Knaut, C. M. and Suleymanzade, A. and Wei, Y.-C. and Assumpcao, D. R. and Stas, P.-J. and Huan, Y. Q. and Machielse, B. and Knall, E. N. and Sutula, M. and Baranes, G. and Sinclair, N. and De-Eknamkul, C. and Levonian, D. S. and Bhaskar, M. K. and Park, H. and Lon{\v{c}}ar, M. and Lukin, M. D.},
   title   = {Entanglement of Nanophotonic Quantum Memory Nodes in a Telecom Network},
   journal = {Nature},
   volume  = {629},
   pages   = {573--578},
   year    = {2024}
 }

@article{Kumar2023,
  author  = {Kumar, Vivek and Chandra, Nitish K. and Seshadreesan, Kaushik P. and Scheller-Wolf, Alan and Tayur, Sridhar},
  title   = {Optimal Entanglement Distillation Policies for Quantum Switches},
  journal = {arXiv preprint arXiv:2305.06804},
  year    = {2023}
}

@article{Zang2025,
  author  = {Zang, Allen and Chen, Xin-An and Chitambar, Eric and Suchara, Martin and Zhong, Tian},
  title   = {Entanglement Purification in Quantum Networks: Guaranteed Improvement and Optimal Time},
  journal = {arXiv preprint arXiv:2505.02286},
  year    = {2025}
}

@article{Haldar2025,
  author  = {Haldar, Stav and Barge, Pratik J. and Cheng, Xiang and Chang, Kai-Chi and Kirby, Brian T. and Khatri, Sumeet and Wong, Chee Wei and Lee, Hwang},
  title   = {Reducing Classical Communication Costs in Multiplexed Quantum Repeaters Using Hardware-Aware Quasi-Local Policies},
  journal = {Communications Physics},
  volume  = {8},
  pages   = {132},
  year    = {2025}
}

\end{document}